\documentclass[10pt]{iopart}

\usepackage{iopams}
\usepackage{mathrsfs}
\usepackage{amsmath, amssymb, amsfonts}
\usepackage{bbm}

\usepackage{amsthm}
\usepackage{mathtools}
\usepackage{latexsym}
\usepackage{cite}
\usepackage{placeins}
\usepackage{graphicx}
\usepackage{booktabs}
\usepackage{tikz}
\usetikzlibrary{arrows.meta}

\theoremstyle{definition}
\newtheorem{theorem}{Theorem}[section]
\newtheorem{lemma}[theorem]{Lemma}
\newtheorem{proposition}[theorem]{Proposition}
\newtheorem{corollary}[theorem]{Corollary}
\newtheorem{definition}{Definition}[section]
\newtheorem{remark}{Remark}[section]

\usepackage[english]{babel}
\usepackage[T1]{fontenc}
\usepackage[utf8]{inputenc}

\providecommand{\D}{\mathrm{d}}
\newcommand{\cB}{\mathcal{B}}

\newcommand{\cF}{\mathcal{F}}
\newcommand{\cE}{\mathcal{E}}

\newcommand{\cP}{\mathcal{P}}

\newcommand{\Jperp}{\mathcal{J}_{\perp}}
\newcommand{\Jpar}{\mathcal{J}_{\parallel}}

\makeatletter
\providecommand{\@makefntext}[1]{\noindent\@makefnmark\enspace#1}
\def\ps@headings{\let\@oddfoot\@empty\let\@evenfoot\@empty
  \def\@evenhead{\thepage\hfil}\def\@oddhead{\hfil\thepage}
  \let\@mkboth\@gobbletwo\let\sectionmark\@gobble\let\subsectionmark\@gobble}
\makeatother
\newcommand{\im}{\mathbbm{i}}
\newcommand{\NB}{N_{\mathrm{B}}}                    
\newcommand{\Dt}{\frac{\mathrm{D}}{\mathrm{D}t}}    
\newcommand{\matD}{\mathrm{D}}                      
\newcommand{\dOm}{\D\Omega}                         
\newcommand{\avg}[2]{\langle #1\rangle_{#2}}        
\newcommand{\Ccfg}{\mathcal{C}}                     

\begin{document}
\title{The Subquantum Fiber Bundle and Global Existence in Extended Pilot-Wave Theory}

\author{Said Mikki}
\address{Zhejiang University/University of Illinois at Urbana-Champaign (ZJU-UIUC) Institute, Zhejiang University, Haining, Zhejiang, China}
\ead{said.m.mikki@gmail.com}

\begin{abstract}
Conventional de Broglie--Bohm dynamics preserves fine-grained departures from quantum equilibrium along particle trajectories, even during coarse-grained relaxation. A prescribed complex source $J$ in the Schr\"odinger equation for the pilot wave $\psi_J$ can generate nonequilibrium and drive the system toward or away from equilibrium. Conventional quantum mechanics is recovered in the source-free regime with initial quantum equilibrium. We formulate this extended pilot-wave theory as a \emph{subquantum fiber bundle} over the space of pilot waves, with sub-probability measures on configuration space as fibers. Its skew-product evolution expresses the one-way coupling between wave and ensemble and admits a sequential Hamiltonian formulation. We establish sufficient conditions for forward global existence of trajectories for almost every initial configuration with respect to the initial ensemble measure. For an ensemble with initial density $P_0$, initial Born domination $P_0\le C_0|\psi_0|^2$ and a one-sided source bound $\operatorname{Im}(J/\psi_J)\ge-M$ away from the nodes yield, through an exact Lagrangian identity, the density estimate $P_t\le C_0e^{2Mt/\hbar}|\psi_J|^2$. This domination enables a first-moment proof without Born equivariance, covering regular and Coulomb-type potentials under the stated analytical hypotheses. Global existence ensures conservation of ensemble probability without requiring invariance of the Born section.
\end{abstract}

\section{Introduction}
\label{sec:intro}

In the de Broglie--Bohm (dBB) theory, a system of particles has definite positions, guided by a wavefunction $\psi$ that obeys the Schr\"odinger equation \cite{Bohm1952Part_I,Bohm1952Part_II,holland1993,dtl2009}. For a normalized wavefunction, the Born rule holds when the particle density $P$ equals $|\psi|^2$, the condition of quantum equilibrium. This equilibrium need not be regarded as a fundamental restriction on the dynamics, but may instead be understood as a contingent statistical state, so that a \emph{subquantum} regime with $P\neq|\psi|^2$ is a genuine possibility with its own physics \cite{Valentini1991a,Valentini1991b,valentini2001,valentini2007}. In the conventional theory, however, the ratio $P/|\psi|^2$ is conserved along Bohmian trajectories, precluding the dynamical generation of nonequilibrium from equilibrium at the fine-grained level. This limitation motivated the introduction of a prescribed complex source field $J(x,t)$ into the Schr\"odinger equation \cite{mikki2026AdP},
\begin{equation}
 \im\hbar\partial_t\psi_J=\hat H\psi_J+J,
 \label{eq:intro-sourced-schrodinger}
\end{equation}
while retaining the conventional guidance law for the particles. The resulting source-extended dBB dynamics was subsequently developed into a subquantum system theory encompassing structural and amplitude nonequilibrium, together with analytical and computational methods for their investigation \cite{MikkiExamples}. Since probability resides in the particle ensemble, the guiding field need not preserve its norm. The source can generate or sustain nonequilibrium at the fine-grained level and drive the system toward or away from quantum equilibrium. Conventional quantum mechanics is recovered in the source-free regime with initial quantum equilibrium.

An essential feature of the extended theory is that the source acts on the pilot wave, which in turn guides the particles, but the particles do not react back on the wave. What mathematical structure underlies this asymmetric dynamical arrangement, and under what conditions do the particle trajectories exist for all forward times? These are the questions addressed in the present paper.

The architecture is a hierarchy of strictly one-way dependence,
\begin{equation}
(\psi_s,J)
\;\xrightarrow{\text{linear forcing}}\;
\psi_J
\;\xrightarrow{\text{guidance map}}\;
v^{\psi_J}
\;\xrightarrow[\ \cP_s\ ]{\text{characteristic transport}}\;
\cP,
\label{eq:hierarchy}
\end{equation}
in which, at an arbitrary starting time $s$, the initial wave $\psi_s:=\psi_J(s)$ and the source $J$ determine $\psi_J$, which in turn determines the guidance field that transports the independently prescribed initial ensemble measure $\cP_s$. The arrows represent, respectively, linear wave evolution, characteristic dynamics on the nodal complement, and measure transport. Our central observation is that this asymmetric dynamical hierarchy admits a natural realization as a skew-product process on a fiber bundle. Pilot waves form the base, particle ensembles occupy its fibers, and the total-space dynamics projects onto wave evolution while transporting the ensemble by the induced guidance field. We call this object the \emph{subquantum fiber bundle}.

For the Hilbert-space realizations of the base considered here, global triviality follows from contractibility and paracompactness. The product structure of the state space does not, however, imply a product dynamics: the evolution in the fiber depends on that in the base, but not conversely. Moreover, because individual particle trajectories may cease to exist, the transported ensemble may lose mass. We therefore take the fiber to be the space of sub-probability measures on configuration space, allowing the ensemble dynamics to be constructed without assuming global existence in advance. A fiber-bundle interpretation of Bohmian probability transport has been noted in connection with quantum equivariance \cite{goldstein2007uniqueness}. We develop this geometric idea into a structural foundation for the source-extended subquantum theory, in which the evolution of the pilot wave and the transport of the particle ensemble are unified within a skew-product dynamical framework. Section~\ref{sec:process} constructs this two-parameter skew-product process, distinguishing the partially defined characteristic flow from the measure transport it induces on the fiber.

The same dynamical asymmetry has a Hamiltonian counterpart. Section~\ref{sec:two-sector-hamiltonian} shows why a single Hamiltonian on the standard canonical product phase space cannot generate unrestricted one-way dynamics: the particle coupling would generally introduce back-reaction on the pilot wave. This leads naturally to a sequential Hamiltonian formulation in which the guidance field generated by the wave sector enters the particle sector as a prescribed dynamical input. The normalized Born measure defines a distinguished section of the bundle over the nonzero waves, whose invariance under the conventional source-free dynamics, where the guidance flow exists almost everywhere for all times, expresses quantum equivariance. With a source, invariance of the Born section is no longer guaranteed. The normalized relative density $\tilde f$ characterizes the ensemble's position relative to this section (Section~\ref{sec:defect}), whereas the unnormalized ratio $f=P/\rho$, with $\rho=|\psi_J|^2$, provides the analytical link to global existence (Section~\ref{sec:exist-criterion}).

The construction of the skew-product process does not guarantee indefinite survival of the particle trajectories. Despite local well-posedness of the guidance equation, a trajectory can terminate in finite time by approaching a node of the pilot wave, approaching a singularity of the potential, or escaping to infinity. For a deterministic theory of particle motion, the exclusion of such events for almost every initial configuration is a question of fundamental importance. In the bundle formulation, the failure of trajectories to survive is recorded by the mass defect $\delta_{t,s}$ of the transported sub-probability measure (Definition~\ref{def:cocycle}). The global existence problem is thus expressed directly in the dynamics of the fiber: under what conditions does the fiber cocycle preserve the total mass of the initial ensemble for all forward times?

In conventional dBB theory, almost-everywhere global existence has been established through probability-flux estimates \cite{berndl1995global_existence} and, subsequently, through a simpler argument based on the integrability of quantities along particle trajectories \cite{teufel2005simple}. A property central to both approaches is the equivariance of the Born density, which allows estimates on the wave and its current to be converted into probabilistic statements about the trajectories. In the source-extended theory, however, the Born intensity obeys a continuity equation with a source term, while the particle ensemble is transported by the guidance field without such a term \cite{mikki2026AdP}. The conventional equivariance relation therefore no longer holds in general, and the mathematical foundation of the classical existence arguments is altered. Can the global existence of Bohmian trajectories nevertheless be established without relying on Born equivariance?

The key to this problem is an exact Lagrangian identity relating the Born intensity $\rho=|\psi_J|^2$ to the Jacobian of the guidance flow (Proposition~\ref{prop:jacobian}). For an initial density satisfying $P_0\leq C_0\rho(\cdot,0)$ almost everywhere and a source satisfying the one-sided bound $\operatorname{Im}(J/\psi_J)\geq-M$ on the regular nodal complement, with $M\geq0$, the identity yields the estimate
\begin{equation}
 P_t(x)\leq C_0e^{2Mt/\hbar}\rho(x,t),
 \label{eq:intro-born-domination}
\end{equation}
for almost every $x$ and each $t\geq0$, where $P_t$ is the density of the transported sub-probability measure. Thus, although the Born intensity is no longer equivariant, it still controls the particle ensemble. This domination suffices to extend the first-moment argument in \cite{teufel2005simple} to the sourced dynamics. Using energy estimates, wave-function regularity and Hardy's inequality, Section~\ref{sec:existence} establishes forward global existence for almost every initial configuration with respect to the initial ensemble measure, under the stated hypotheses, including both regular and Coulomb-type potentials. When the source vanishes, the result recovers the classical forward existence statements for the class of data considered.

The one-sided source bound controls the depletion of Born intensity and admits a weaker formulation in terms of its accumulated contribution along particle trajectories. The pointwise bound implies that a continuous source must vanish at simple vortex nodes of the pilot wave. For regular potentials, the pointwise bound is satisfied by sufficiently small, regular sources of compact space-time support lying away from the nodes of the source-free pilot wave (Corollary~\ref{cor:global-small}). A moving-node example (Remark~\ref{rem:A5-moving-node}) demonstrates the possibility of finite-time termination when the bound fails, even when the guidance velocity admits a continuation through the node. Global existence and invariance of the Born section nevertheless remain distinct: the source can generate Born intensity in regions not reached by the globally surviving particle trajectories.

We work with $N$ particles on the configuration space $\Ccfg=\mathbb{R}^{3N}$. The regular bundle construction uses the Sobolev base $H^k(\Ccfg)$, with $k>3N/2+2$ for the required guidance-field regularity (Lemma~\ref{lem:guidance-regularity}), whereas the global existence analysis employs the Hamiltonian domain $D(\hat H)$ with its graph norm (defined in the proof of Theorem~\ref{thm:base}), accommodating both regular and singular potentials. Section~\ref{sec:theory} recalls the source-extended theory; Sections~\ref{sec:process} and~\ref{sec:ham} develop its bundle dynamics and Hamiltonian structure; and Section~\ref{sec:existence} establishes global existence. \ref{app:regularity} establishes sufficient conditions for the wave-function regularity used in the existence theorem.

\section{The Source-Extended Theory}
\label{sec:theory}

The subquantum fiber bundle combines three dynamical objects: a pilot wave driven by a prescribed source, its induced guidance field, and the ensemble transported by that field. We formulate the source-extended theory developed in \cite{mikki2026AdP,MikkiExamples} for $N$ particles in the functional-analytic setting needed for the bundle construction. The local rate of source-induced creation or depletion of Born intensity governs the Born weight and relative densities. The normalized relative density characterizes the ensemble relative to the Born section, while the unnormalized ratio underlies the global existence proof.

Consider $N$ particles of positive masses $m_1,\ldots,m_N$ and positions $\mathbf{x}_1,\ldots,\mathbf{x}_N\in\mathbb R^3$. A configuration is a point $x=(\mathbf{x}_1,\ldots,\mathbf{x}_N)$ in the configuration space $\Ccfg\coloneqq\mathbb R^{3N}$, of dimension $d\coloneqq3N$ and volume element $\dOm\coloneqq\D^3 x_1\cdots\D^3 x_N$. We denote differentiation with respect to $\mathbf{x}_i$ by $\nabla_i$, with $\Delta_i\coloneqq\nabla_i\cdot\nabla_i$. For the regular bundle construction of Section~\ref{sec:process}, the pilot wave takes values in the Sobolev space $H^k(\Ccfg)$ of square-integrable functions with square-integrable weak derivatives up to order $k$, where $k\in\mathbb N$ and $k>d/2+2$. The Sobolev embedding theorem \cite{adams2003sobolev} gives
\begin{equation}
 H^k(\Ccfg)\hookrightarrow C_{\mathrm b}^2(\Ccfg),
 \label{eq:sobolev-embedding}
\end{equation}
where $C_{\mathrm b}^2(\Ccfg)$ denotes the space of functions with bounded continuous derivatives through second order, including the functions themselves. This ensures local spatial Lipschitz regularity of the guidance field away from the nodes, as established in Lemma~\ref{lem:guidance-regularity}.

The pilot wave obeys the Schr\"odinger equation with a prescribed complex source $J(x,t)$,
\begin{equation}
 \im\hbar\partial_t\psi_J=\hat H\psi_J+J,\qquad
 \hat H\coloneqq-\sum_{i=1}^N\frac{\hbar^2}{2m_i}\Delta_i+V(x),
 \label{eq:sourced-schrodinger}
\end{equation}
where $V$ is a real potential. The assumptions on the Hamiltonian and the source are specified in Sections~\ref{sec:process} and~\ref{sec:existence} for the respective functional-analytic settings.

To characterize the local action of the source relative to the evolving wave, we introduce the complex scalar field
\begin{equation}
 W\coloneqq\frac{J}{\psi_J}=\operatorname{Re}W+\im\frac{\hbar}{2}\Gamma,\qquad
 \Gamma\coloneqq\frac{2}{\hbar}\operatorname{Im}\frac{J}{\psi_J},
 \label{eq:gamma}
\end{equation}
defined wherever $\psi_J\neq0$. The field $W$ has the dimensions of energy, while $\Gamma$ has the dimensions of an inverse time. The physical roles of the real and imaginary components of $W$ become apparent in the polar representation of the wave.

On the regular nodal complement, write the pilot wave locally in polar form $\psi_J=R_Je^{\im S_J/\hbar}$, where $R_J=|\psi_J|$ and $\rho\coloneqq R_J^2$ is the Born intensity. The phase action $S_J$ need not admit a globally single-valued representative: its gradient has circulation $2\pi n\hbar$, $n\in\mathbb Z$, around a closed curve avoiding the nodes and potential singularities at a fixed time. The guidance field, however, is independent of the choice of local phase branch and is given by \cite{holland1993}
\begin{equation}
 v_i^{\psi_J}\coloneqq\frac{1}{m_i}\nabla_iS_J=\frac{\hbar}{m_i}\operatorname{Im}\frac{\nabla_i\psi_J}{\psi_J},\qquad i=1,\ldots,N,
 \label{eq:velocity}
\end{equation}
where $v\coloneqq(v_1^{\psi_J},\ldots,v_N^{\psi_J})$ is the resulting configuration-space vector field on this domain. The projections of the source parallel and perpendicular to the local phase of the wave are
\begin{equation}
 \Jpar\coloneqq\operatorname{Re}(Je^{-\im S_J/\hbar}),\qquad
 \Jperp\coloneqq\operatorname{Im}(Je^{-\im S_J/\hbar}),
 \label{eq:source-projections}
\end{equation}
so that $\operatorname{Re}W=\Jpar/R_J$ and $\Gamma=2\Jperp/(\hbar R_J)$. Separating the imaginary and real parts of the sourced Schr\"odinger equation gives the sourced Madelung equations \cite{mikki2026AdP,MikkiExamples},
\begin{align}
 \partial_t\rho+\sum_{i=1}^N\nabla_i\!\cdot(\rho\,v_i^{\psi_J})&=\Gamma\rho, \label{eq:rho-eq}\\
 \partial_tS_J+\sum_{i=1}^N\frac{|\nabla_iS_J|^2}{2m_i}+V+Q^{\mathrm B}_J+Q^{\mathrm{src}}_J&=0, \label{eq:S-eq}
\end{align}
where $Q^{\mathrm B}_J\coloneqq-\sum_i\frac{\hbar^2}{2m_i}\Delta_iR_J/R_J$ is the Bohm quantum potential and $Q^{\mathrm{src}}_J\coloneqq\operatorname{Re}W$ is the source-induced quantum potential introduced in \cite{mikki2026AdP}.

The two projections of the source play distinct roles within a coupled system. The parallel projection $\Jpar$ contributes directly to the phase equation and thereby affects the guidance field, whereas the perpendicular projection $\Jperp$ creates or depletes Born intensity according to the sign of $\Gamma$. The local production term admits the expression $\Gamma\rho=(2/\hbar)\operatorname{Im}(\bar\psi_JJ)$, which remains defined even at nodes where the ratio $W$ is undefined. The Born intensity thus need not have constant total mass. Although $\operatorname{Re}W$ enters the phase equation in the same way as a potential, it depends on the evolving wave through the ratio $J/\psi_J$; the prescribed source $J$ is the independent driving field. The distinction between the guidance of trajectories and the production of Born intensity will be central to the ensemble dynamics.

The particles follow the guidance law $\dot q=v(q,t)$, where $q=(\mathbf{q}_1,\ldots,\mathbf{q}_N)\in\Ccfg$. We represent the particle ensemble at time $t$ by the measure $\cP_t$. When $\cP_t$ is absolutely continuous with respect to $\dOm$, we denote its density by $P(x,t)$, so that $\D\cP_t=P(x,t)\,\dOm$ (also written $\cP_t=P_t\,\dOm$ with $P_t=P(\cdot,t)$). On the regular space-time nodal complement the ensemble satisfies the continuity equation
\begin{equation}
 \partial_t P+\sum_{i=1}^N\nabla_i\!\cdot(P\,v_i^{\psi_J})=0,
 \label{eq:P-eq}
\end{equation}
understood in the weak sense for nonsmooth densities \cite{MikkiExamples}. Although this equation contains no local production term, the total ensemble mass may decrease if particle trajectories terminate at the boundary of the regularity domain. This possibility will be incorporated into the fiber dynamics of Section~\ref{sec:process}.

For ensembles absolutely continuous with respect to the Born intensity measure $\mu_t\coloneqq\rho\,\dOm$, introduce the relative density $f$ (the Radon--Nikodym derivative) and the material derivative along the guidance field,
\begin{equation}
 f\coloneqq\frac{\D\cP_t}{\D\mu_t}=\frac{P}{\rho},\qquad
 \Dt\coloneqq\partial_t+\sum_{i=1}^Nv_i^{\psi_J}\cdot\nabla_i.
 \label{eq:relative-density-derivative}
\end{equation}
Here $P/\rho$ is understood $\mu_t$-almost everywhere.
Taking the material derivative of $f=P/\rho$ and substituting Eqs.~\eqref{eq:rho-eq} and~\eqref{eq:P-eq} for sufficiently regular densities eliminates the velocity divergence and gives the exact Lagrangian law \cite{MikkiExamples},
\begin{equation}
 \Dt f=-\Gamma f,\qquad
 f(q(t),t)=f(q(s),s)\exp\!\left[-\int_s^t\Gamma(q(\tau),\tau)\,\D\tau\right],
 \label{eq:f-transport}
\end{equation}
along surviving trajectories. The Jacobian identity of Section~\ref{sec:existence} extends this relation to the absolutely continuous ensembles considered in the global existence theorem. The source thus affects the relative density both through the rate $\Gamma$ and through the characteristics along which this rate is integrated. Since the Born intensity need not have unit mass, the ratio $f$ does not in general compare two normalized probability densities.

The total mass of the Born intensity is the Born weight $\NB(t)\coloneqq\int_\Ccfg\rho\,\dOm=\|\psi_J(t)\|_{L^2}^2$. For a time-independent self-adjoint Hamiltonian and $J\in L^1_{\mathrm{loc}}(\mathbb R;L^2(\Ccfg))$, Duhamel's formula~\eqref{eq:duhamel} expresses the interaction-picture wave $e^{\im(t-s)\hat H/\hbar}\psi_J(t)$ as the initial wave plus an indefinite Bochner integral with locally integrable integrand. It is therefore locally absolutely continuous in $L^2$, with derivative $-(\im/\hbar)e^{\im(t-s)\hat H/\hbar}J(t)$ almost everywhere. Unitarity thus permits differentiation of the Born weight, with the inner product taken linear in its second argument. On intervals where $\NB>0$, introduce the normalized Born density $\tilde\rho\coloneqq\rho/\NB$ and the mean source rate $\avg{\Gamma}{\tilde\rho}\coloneqq\int_\Ccfg\Gamma\tilde\rho\,\dOm$. The Born-weight evolution law derived in \cite{MikkiExamples} then takes the form
\begin{equation}
 \frac{\D\NB}{\D t}=\frac{2}{\hbar}\operatorname{Im}\langle\psi_J,J\rangle=\int_\Ccfg\Gamma\rho\,\dOm=\NB\,\avg{\Gamma}{\tilde\rho}.
 \label{eq:NB-evolution}
\end{equation}
The first two equalities remain valid almost everywhere even if the Born weight vanishes, with the production term understood in its node-safe form. Equation~\eqref{eq:NB-evolution} expresses the net production or depletion of Born intensity by the source.

The normalized Born density defines a probability measure $\sigma_t\coloneqq\tilde\rho\,\dOm$, which will determine the Born section of the subquantum fiber bundle in Section~\ref{sec:ham}. For ensembles absolutely continuous with respect to this measure, introduce the normalized relative density $\tilde f\coloneqq\D\cP_t/\D\sigma_t=\NB f=P/\tilde\rho$. Combining Eqs.~\eqref{eq:f-transport} and~\eqref{eq:NB-evolution} gives the normalized Lagrangian transport law \cite{MikkiExamples},
\begin{equation}
 \Dt\tilde f=\tilde f\bigl(\avg{\Gamma}{\tilde\rho}-\Gamma\bigr).
 \label{eq:ftilde-transport}
\end{equation}
Structural equilibrium $\cP_t=\sigma_t$ (equivalently $\tilde f=1$ $\sigma_t$-almost everywhere) is distinct from amplitude equilibrium $\NB=1$. A spatially uniform source rate $\Gamma$ can change $\NB$ while leaving $\tilde f$ constant along surviving trajectories, whereas spatial variations of $\Gamma$ about its Born average can generate structural nonequilibrium from equilibrium. When the ensemble has unit mass, $\tilde f$ compares two probability densities; the unnormalized ratio $f$ underlies the global existence theorem.

For $J=0$, the source rate vanishes, the Born weight is constant, and the Born intensity satisfies the same continuity equation as the particle ensemble. Both relative densities are consequently constant along surviving trajectories. Together with global existence for the class of admissible data considered here, this recovers the preservation of quantum equilibrium in conventional de Broglie--Bohm theory \cite{teufel2005simple,berndl1995global_existence}. In the presence of a source, the normalized Born measure need not remain equivariant even when all particle trajectories survive. The distinction between the evolution of the pilot wave, the transport of the ensemble and the preservation of its mass leads naturally to the dynamical structure developed in the next section.

\section{The Subquantum Fiber Bundle and its Skew-Product Process}
\label{sec:process}

The dynamical hierarchy $J\to\psi_J\to v^{\psi_J}\to\cP$ established in the preceding section admits a natural geometrical interpretation. The pilot wave evolves independently of the particle ensemble, whereas the evolution of the ensemble is determined by the guidance field of the wave. This dynamical asymmetry suggests a fiber-bundle formulation in which the pilot waves constitute the base and the particle ensembles occupy the fibers. We construct the geometry independently of time and then formulate a two-parameter skew-product process on its invariant admissible domain. Under suitable hypotheses, the base evolution is global, whereas the fiber transport is induced by partially defined characteristic maps. This distinction leads to a measure-theoretic characterization of global existence in terms of preservation of ensemble mass.

\subsection{Construction of the skew-product process}

We begin by specifying the geometry of the state space independently of its dynamics. A point of the base represents a pilot wave, while the fiber over that point contains the possible particle ensembles associated with it. The possibility that particle trajectories cease to exist in finite time motivates the inclusion of ensembles of total mass less than one.

\begin{definition}[Subquantum fiber bundle]
\label{def:bundle}
The \emph{subquantum fiber bundle} is a locally trivial topological fiber bundle $\pi:\cE\longrightarrow\cB$, where $\cE$ is the total space, $\cB$ is the space of pilot waves, and the typical fiber is the space $\cF:=\cF_{\le1}(\Ccfg)$ of nonnegative finite Borel measures $\cP$ on configuration space satisfying $\cP(\Ccfg)\le1$. The space $\cF$ is endowed with the narrow topology (weak convergence against bounded continuous test functions), in which $\cP_n\to\cP$ if $\int_{\Ccfg}\varphi\,\D\cP_n\to\int_{\Ccfg}\varphi\,\D\cP$ for every $\varphi\in C_{\mathrm b}(\Ccfg)$. For each $\psi\in\cB$, the corresponding fiber is $\cE_\psi:=\pi^{-1}(\psi)$. Local triviality means that each base point admits an open neighborhood $U\subseteq\cB$ and a homeomorphism $\tau_U:\pi^{-1}(U)\to U\times\cF$ satisfying $\operatorname{pr}_1\circ\tau_U=\pi|_{\pi^{-1}(U)}$, where $\operatorname{pr}_1$ denotes the projection onto the first factor. The trivializations are understood in the usual setting of a topological structure group acting continuously on $\cF$.
\end{definition}

In the functional-analytic realization considered here, the base is the Sobolev space $\cB=H^k(\Ccfg)$, with $k>d/2+2$. This regularity ensures that the guidance field is locally Lipschitz away from the nodes of the pilot wave, as established in Lemma~\ref{lem:guidance-regularity} using the Sobolev embedding~\eqref{eq:sobolev-embedding}. As a Hilbert space, $\cB$ is paracompact and contractible, the latter property following from the continuous contraction $\psi\mapsto(1-\lambda)\psi$, $0\leq\lambda\leq1$. By the standard triviality theorem for locally trivial fiber bundles over contractible paracompact spaces \cite[Chap.~4]{husemoller1994fibre}, the subquantum fiber bundle is globally trivial: $\cE\cong\cB\times\cF$. Since all particle ensembles in the present theory are measures on a common configuration space, we adopt the product realization in which a point of the total space is represented by $(\psi,\cP)$, with $\pi(\psi,\cP)=\psi$. For more general wave spaces possessing different topological properties, global triviality need not hold.

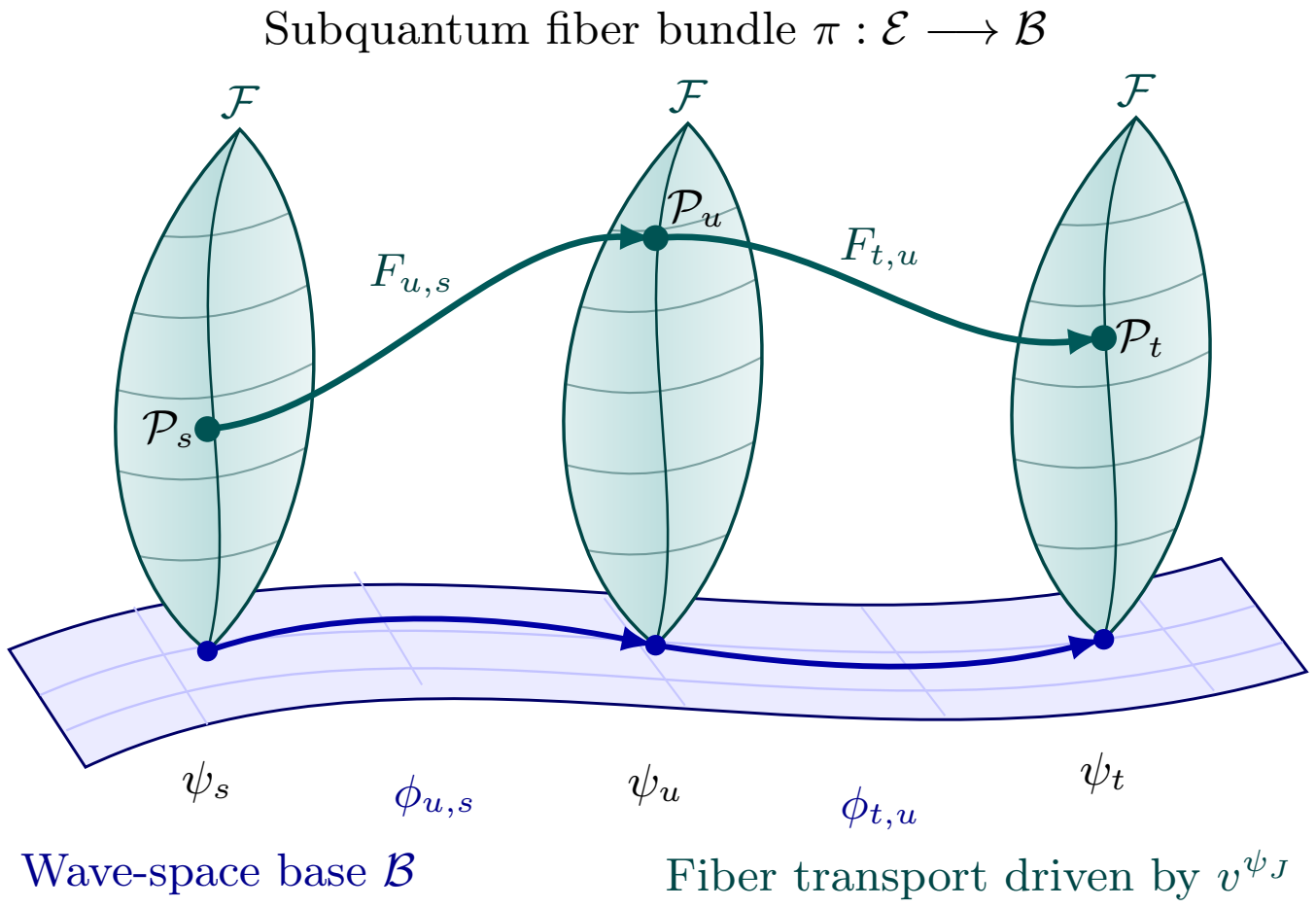
\begin{figure}[t]
\centering
\begin{tikzpicture}[x=1cm,y=1cm,>=Latex,font=\small,
  basepath/.style={draw=blue!65!black,line width=1.1pt,-{Latex[length=2.3mm]}},
  ensflow/.style={draw=teal!70!black,line width=1.25pt,-{Latex[length=2.4mm]}},
  every node/.style={inner sep=2pt}]
\path[fill=blue!8,draw=blue!40!black,line width=.55pt]
 (-.65,.05) .. controls (2.0,1.12) and (4.8,-.20) .. (7.6,.67)
 -- (8.18,-.10) .. controls (5.2,-1.00) and (2.25,.37) .. (-.13,-.75) -- cycle;
\draw[blue!24,line width=.45pt] (-.44,-.26) .. controls (2.0,.81) and (5.0,-.53) .. (7.83,.35);
\draw[blue!24,line width=.45pt] (-.26,-.50) .. controls (2.2,.55) and (5.0,-.80) .. (8.02,.10);
\foreach \xa/\ya/\xb/\yb in {.2/.34/.70/-.46,1.7/.58/2.16/-.19,3.4/.40/3.95/-.33,5.15/.34/5.72/-.40,6.95/.50/7.55/-.23}
  \draw[blue!22,line width=.4pt] (\xa,\ya)--(\xb,\yb);
\coordinate (bs) at (.7,.04);
\coordinate (bu) at (3.75,.08);
\coordinate (bt) at (6.8,.12);
\foreach \x/\y in {.7/.04,3.75/.08,6.8/.12}{
  \begin{scope}[shift={(\x,\y)}]
    \shade[left color=teal!7,right color=teal!30]
      (0,0) .. controls (-.83,.65) and (-.91,2.40) .. (.22,3.55)
      .. controls (-.28,2.49) and (.28,1.04) .. (0,0) -- cycle;
    \shade[left color=teal!25,right color=teal!5]
      (0,0) .. controls (.28,1.04) and (-.28,2.49) .. (.22,3.55)
      .. controls (.92,2.84) and (.93,.91) .. (0,0) -- cycle;
    \draw[teal!55!black,line width=.65pt]
      (0,0) .. controls (-.83,.65) and (-.91,2.40) .. (.22,3.55)
      .. controls (.92,2.84) and (.93,.91) .. (0,0);
    \draw[teal!52!black,line width=.48pt]
      (0,0) .. controls (.28,1.04) and (-.28,2.49) .. (.22,3.55);
    \begin{scope}
      \clip (0,0) .. controls (-.83,.65) and (-.91,2.40) .. (.22,3.55)
        .. controls (.92,2.84) and (.93,.91) .. (0,0);
      \foreach \h in {.70,1.25,1.80,2.35,2.90}{
        \draw[teal!48!black,opacity=.43,line width=.40pt]
          (-1,\h+.09) .. controls (-.40,\h-.10) and (.08,\h-.25) .. (.97,\h+.30);
      }
    \end{scope}
    \node[above,text=teal!55!black] at (.22,3.55) {$\cF$};
  \end{scope}
}
\coordinate (es) at (.7,1.55);
\coordinate (eu) at (3.75,2.85);
\coordinate (et) at (6.8,2.17);
\draw[ensflow] (es) .. controls (1.7,1.64) and (2.67,2.89) .. (eu);
\draw[ensflow] (eu) .. controls (4.82,2.95) and (5.68,2.05) .. (et);
\node[above,align=center,text=teal!50!black] at (2.09,2.37) {$F_{u,s}$};
\node[above,align=center,text=teal!50!black] at (5.28,2.55) {$F_{t,u}$};
\draw[basepath] (bs) .. controls (1.65,.37) and (2.8,.27) .. (bu);
\draw[basepath] (bu) .. controls (4.8,-.08) and (5.75,-.14) .. (bt);
\node[below,text=blue!55!black] at (2.25,-.72) {$\phi_{u,s}$};
\node[below,text=blue!55!black] at (5.28,-.80) {$\phi_{t,u}$};
\foreach \point in {bs,bu,bt}{\fill[blue!65!black] (\point) circle (2pt);}
\foreach \point in {es,eu,et}{\fill[teal!65!black] (\point) circle (2.5pt);}
\node[left] at (es) {$\cP_s$};
\node[above right] at (eu) {$\cP_u$};
\node[right] at (et) {$\cP_t$};
\node[below] at (.7,-.63) {$\psi_s$};
\node[below] at (3.75,-.65) {$\psi_u$};
\node[below] at (6.8,-.57) {$\psi_t$};
\node[font=\small,anchor=west,text=blue!55!black] at (-.65,-1.48) {Wave-space base $\cB$};
\node[font=\small,anchor=east,text=teal!55!black] at (8.18,-1.48) {Fiber transport driven by $v^{\psi_J}$};
\node[font=\small] at (3.75,4.25) {Subquantum fiber bundle $\pi:\cE\longrightarrow\cB$};
\end{tikzpicture}
\caption{Schematic geometry and dynamics of the subquantum fiber bundle. The pilot waves form the base $\cB$, and each fiber consists of the possible sub-probability measures on configuration space. The base evolves through the two-parameter process $\phi_{t,s}$, while the corresponding fiber evolution $F_{t,s}$ transports the particle ensembles through the guidance flow generated by the evolving pilot wave.}
\label{fig:subquantum-bundle}
\end{figure}

The measure-theoretic formulation accommodates both ensembles admitting densities and more general particle distributions, while permitting ensemble transport without presupposing global existence of the underlying trajectories. The use of sub-probability measures allows for possible loss of ensemble mass during the evolution. Global existence and the consequent preservation of ensemble mass under suitable sufficient conditions will be established in Section~\ref{sec:existence}. Figure~\ref{fig:subquantum-bundle} illustrates the geometrical structure of the bundle and the one-way coupling of its dynamics.

To define a global evolution on the Sobolev base $\cB$, we establish well-posedness of the sourced Schr\"odinger equation in $H^k(\Ccfg)$.

\begin{theorem}[Base process]
\label{thm:base}
Let $\cB=H^k(\Ccfg)$ be the base of the subquantum fiber bundle, and assume
\begin{enumerate}
\item[(B1)] The time-independent Hamiltonian $\hat H$ is self-adjoint on $L^2(\Ccfg)$, with $H^k(\Ccfg)\subset D(\hat H)$. Its propagator $U(t):=e^{-\im\hat Ht/\hbar}$ preserves $H^k(\Ccfg)$ and satisfies $\|U(t)\|_{H^k\to H^k}\le Ce^{\omega|t|}$ for all $t\in\mathbb{R}$, with constants $C\ge1$ and $\omega\ge0$.
\item[(B2)] $\psi_s\in H^k(\Ccfg)$.
\item[(B3)] $J\in L^1_{\mathrm{loc}}(\mathbb{R};H^k(\Ccfg))$.
\end{enumerate}
Then the Cauchy problem $\im\hbar\partial_t\psi_J=\hat H\psi_J+J$, $\psi_J(s)=\psi_s$, has a unique mild solution $\psi_J\in C(\mathbb{R};H^k(\Ccfg))$, given by Duhamel's formula
\begin{equation}
 \psi_J(t)=U(t-s)\psi_s-\frac{\im}{\hbar}\int_s^tU(t-\tau)J(\tau)\,\D\tau.
 \label{eq:duhamel}
\end{equation}
The solution depends continuously on the initial wave and the source in the topology of $H^k(\Ccfg)\times L^1_{\mathrm{loc}}(\mathbb{R};H^k(\Ccfg))$, with values in $C_{\mathrm{loc}}(\mathbb{R};H^k(\Ccfg))$. Moreover, it is locally absolutely continuous in $L^2(\Ccfg)$ and satisfies the evolution equation almost everywhere in time. If, in addition, $J\in C(\mathbb{R};L^2(\Ccfg))$, then $\psi_J\in C^1(\mathbb{R};L^2(\Ccfg))$.
\end{theorem}
\begin{proof}
By (B1) and Stone's theorem \cite{stone1932linear}, \cite[Thm.~VIII.7]{reed1980functional_1}, $U(t)$ is a strongly continuous unitary group on $L^2(\Ccfg)$. The restriction of $U(t)$ to $H^k$ is locally bounded by (B1); its strong continuity in $L^2$, weak compactness of closed bounded balls in $H^k$ and the continuous inclusion $H^k\hookrightarrow L^2$ imply weak continuity in $H^k$. Thus the restricted group is strongly continuous in $H^k$ by the weak-continuity theorem for semigroups \cite[Thm.~I.5.8]{engel2000one}, applied in both time directions.

By (B3) and the group bound in (B1), the standard variation-of-constants formula \cite[Sec.~4.2]{pazy1983semigroups} gives the unique continuous mild solution~\eqref{eq:duhamel}, since its integrand is Bochner integrable in $H^k$ on compact time intervals. Let $\psi$ and $\widetilde\psi$ denote the solutions corresponding to data $(\psi_s,J)$ and $(\widetilde\psi_s,\widetilde J)$. For any compact interval $I$ containing $s$, subtraction of~\eqref{eq:duhamel} and (B1) give
\begin{equation}
 \|\psi-\widetilde\psi\|_{C(I;H^k)}
 \le Ce^{\omega|I|}\bigl(\|\psi_s-\widetilde\psi_s\|_{H^k}
 +\hbar^{-1}\|J-\widetilde J\|_{L^1(I;H^k)}\bigr),
 \label{eq:base-stability}
\end{equation}
where $|I|$ denotes its length.

The Hamiltonian domain $D(\hat H)$ is a Hilbert space with the graph norm $\|u\|_{D(\hat H)}^2\coloneqq\|u\|_{L^2}^2+\|\hat Hu\|_{L^2}^2$. By (B1) and the closed graph theorem, the inclusion $H^k\hookrightarrow D(\hat H)$ is continuous, so $\hat H\psi_J(t)$ is continuous in $L^2$. By~\eqref{eq:duhamel}, the interaction-picture wave $U(-t)\psi_J(t)$ is locally absolutely continuous in $H^k$, with derivative $-(\im/\hbar)U(-t)J(t)$ almost everywhere. The estimate $\|(U(t)-U(r))f\|_{L^2}\le|t-r|\|\hat Hf\|_{L^2}/\hbar$ for $f\in D(\hat H)$ then gives local absolute continuity of $\psi_J$ in $L^2$. Differentiation yields $\partial_t\psi_J=-(\im/\hbar)(\hat H\psi_J+J)$ almost everywhere, and continuity of $J$ in $L^2$ gives the stated $C^1$ regularity.
\end{proof}

Theorem~\ref{thm:base} establishes the global well-posedness of the pilot-wave evolution independently of the particle ensemble. A sufficient condition for hypothesis (B1) is that the Hamiltonian be of the form $\hat H=\hat H_0+V$, with a real potential $V\in W^{k,\infty}(\Ccfg)$, the Sobolev space of essentially bounded functions with essentially bounded weak derivatives up to order $k$. The free Hamiltonian $\hat H_0$ is self-adjoint on $H^2(\Ccfg)$, so the bounded symmetric perturbation $V$ gives self-adjointness of $\hat H$ on the same domain by the Kato--Rellich theorem \cite[Thm.~X.12]{reed1975functional_2}. Bounded weak derivatives of $V$ through order $k$ make multiplication by $V$ a bounded operator $M_V$ on $H^k(\Ccfg)$. Since the free propagator is an isometry on $H^k$, the bounded perturbation theorem \cite[Chap.~III, Sec.~1]{engel2000one}, \cite[Sec.~3.1]{pazy1983semigroups}, applied in both time directions, yields the estimate $\|U(t)\|_{H^k\to H^k}\le\exp(|t|\|M_V\|_{H^k\to H^k}/\hbar)$ for the restriction of the $L^2$ propagator to $H^k$, establishing (B1).

Other classes of potentials may require different realizations of the wave space. For the Hamiltonian-domain setting of Section~\ref{sec:exist-setting}, including Coulomb-type potentials, we use $D(\hat H)$ with its graph norm under (A1). The fiber dynamics then proceeds along sourced solutions possessing the additional regularity specified in (A3) of that section.

\begin{definition}[Base process]
\label{def:base}
For a prescribed source $J$, the \emph{base process} is the two-parameter family of maps $\phi_{t,s}:\cB\to\cB$, $t,s\in\mathbb{R}$, defined by $\phi_{t,s}\psi_s:=\psi_J(t)$, where $\psi_J$ is given by \eqref{eq:duhamel}. By uniqueness of the solution, the maps satisfy, for all $t,r,s\in\mathbb{R}$,
\begin{equation}
 \phi_{s,s}=\mathrm{id},\qquad
 \phi_{t,r}\circ\phi_{r,s}=\phi_{t,s},\qquad
 \phi_{t,s}^{-1}=\phi_{s,t}.
 \label{eq:base-identities}
\end{equation}
By the continuous dependence established in Theorem~\ref{thm:base}, the base evolution is therefore a family of homeomorphisms of $\cB$, generally affine and nonautonomous.
\end{definition}

We now turn from the evolution of the pilot wave on the base to the dynamics it induces in the fibers. Fix an initial time $s$ and an initial wave $\psi_s$, and write $\psi_\tau:=\phi_{\tau,s}\psi_s$. At each time $\tau$, the guidance field is defined on the nodal complement $U_\tau:=\{x\in\Ccfg:\psi_\tau(x)\neq0\}$. The corresponding space-time domain is
\begin{equation}
 G:=\{(x,\tau)\in\Ccfg\times\mathbb{R}:\psi_\tau(x)\neq0\}.
 \label{eq:guidance-domain}
\end{equation}
On this domain, the evolving pilot wave generates the nonautonomous configuration-space dynamics $\dot q=v^{\psi_\tau}(q)$, through which the ensemble is transported between fibers. The regularity required for the local existence and uniqueness of these trajectories follows directly from the Sobolev topology of the base.

\begin{lemma}[Regularity of the guidance field]
\label{lem:guidance-regularity}
Under hypotheses (B1)--(B3), $G$ is open, and the guidance field $v^{\psi_\tau}(x)$ and its spatial derivative $D_xv^{\psi_\tau}(x)$ are jointly continuous on $G$. In particular, the guidance field is locally Lipschitz in the spatial variable, locally uniformly in time: every point of $G$ admits a product neighborhood $B\times I\subset G$, with $B$ an open ball and $I$ an open time interval, and a constant $L_v$ such that $|v^{\psi_\tau}(x)-v^{\psi_\tau}(y)|\le L_v|x-y|$ for all $x,y\in B$ and $\tau\in I$.
\end{lemma}
\begin{proof}
Since $k>d/2+2$, the continuous Sobolev embedding $H^k(\Ccfg)\hookrightarrow C_{\mathrm b}^2(\Ccfg)$ \cite{adams2003sobolev}, together with the continuity of $\tau\mapsto\psi_\tau$ in $H^k(\Ccfg)$, implies joint continuity of the wave and its first two spatial derivatives. In particular, $G$ is open. On $G$, the wave is nonzero, so the continuity of the guidance field and its spatial derivative follows from \eqref{eq:velocity} and the quotient rule. Choosing a product neighborhood whose compact closure lies in $G$, the spatial derivative is bounded there, and the stated Lipschitz estimate follows from the mean value inequality.
\end{proof}

The significance of the condition $k>d/2+2$ is that the regularity necessary for the characteristic dynamics is inherited from the regularity of the base trajectory. In the Hamiltonian-domain setting, the same local regularity follows from (A3) of Section~\ref{sec:exist-setting} on the configuration space with the singular set removed. We may therefore establish the local existence of the particle trajectories in both settings.

\begin{proposition}[Maximal characteristic flow]
\label{thm:fiber}
Assume (B1)--(B3) in the Sobolev-base setting, or consider a sourced solution satisfying (A3) in the Hamiltonian-domain setting of Section~\ref{sec:exist-setting}. For singular potentials, $\Ccfg$ in the definitions of $U_\tau$ and $G$ is replaced by $\Ccfg_{\mathcal Z}=\Ccfg\setminus\mathcal Z$. For every initial configuration $q_0\in U_s$, the characteristic equation
\begin{equation}
 \dot q(\tau)=v^{\psi_\tau}(q(\tau)),\qquad q(s)=q_0,
 \label{eq:characteristic-ode}
\end{equation}
has a unique maximal forward solution $q(\cdot\,;s,q_0)$ on an interval $[s,T^+(s,q_0))$. If $T^+(s,q_0)$ is finite, then $(q(\tau),\tau)$ leaves every compact subset of $G$ as $\tau\to T^+(s,q_0)$. The domain of the maximal forward solutions, $\mathcal D_s:=\{(\tau,q_0)\in[s,\infty)\times U_s:\tau<T^+(s,q_0)\}$, is relatively open in $[s,\infty)\times U_s$. The solution map and its derivative with respect to $q_0$ are jointly continuous on $\mathcal D_s$.
\end{proposition}
\begin{proof}
Under (B1)--(B3), Lemma~\ref{lem:guidance-regularity} establishes the continuity and spatial local Lipschitz regularity of the guidance field. Under (A3), the same properties follow from the assumed regularity of the wave on the regular nodal complement. The Picard--Lindel\"of theorem therefore gives local existence and uniqueness, while the continuation theorem gives the maximal solution and the stated finite-time obstruction \cite[Chap.~II, Thms.~1.1 and 3.1]{hartman1964ode}. The openness of $\mathcal D_s$ and the joint continuity of the solution and its spatial derivative follow from the continuous and differentiable dependence theorems for ordinary differential equations \cite[Chap.~V, Thms.~2.1 and 3.1]{hartman1964ode}.
\end{proof}

Proposition~\ref{thm:fiber} establishes a characteristic dynamics on configuration space, but the maximal time of existence may depend on the initial configuration. To construct the ensemble evolution, we must therefore distinguish those initial configurations whose trajectories survive until a prescribed time from those whose trajectories terminate earlier. This leads to the following two objects.

\begin{definition}[Surviving set and flow map]
\label{def:flow}
For $t\ge s$, the \emph{surviving set}
\begin{equation}
 \Omega_{t,s}(\psi_s):=\{q_0\in U_s:T^+(s,q_0)>t\}
 \label{eq:surviving-set}
\end{equation}
consists of the initial configurations whose trajectories exist throughout $[s,t]$. The corresponding \emph{flow map} is $\chi_{t,s}^{\psi_s}:\Omega_{t,s}(\psi_s)\to U_t$, defined by $\chi_{t,s}^{\psi_s}(q_0):=q(t;s,q_0)$.
\end{definition}

\begin{corollary}[Diffeomorphism of the surviving flow]
\label{cor:local-diffeo}
The surviving set $\Omega_{t,s}(\psi_s)$ is open, and the flow map $\chi_{t,s}^{\psi_s}$ is an orientation-preserving $C^1$ diffeomorphism onto its image in $U_t$.
\end{corollary}
\begin{proof}
Openness of the surviving set and continuous differentiability of the flow map follow from Proposition~\ref{thm:fiber}. Injectivity follows from uniqueness of the characteristic equation, applied backward along the surviving trajectories. Furthermore, the derivative matrix $A(\tau):=D_{q_0}q(\tau;s,q_0)$ satisfies the variational equation $\dot A(\tau)=D_xv^{\psi_\tau}(q(\tau;s,q_0))A(\tau)$ with $A(s)=I_d$.
The fundamental matrix remains invertible throughout the interval of existence, and continuity of its determinant gives $\det A(\tau)>0$. The inverse function theorem then establishes the stated diffeomorphism property.
\end{proof}

The openness of the surviving set ensures its measurability and the stability of finite-time survival under sufficiently small perturbations of the initial configuration. The diffeomorphism property expresses the deterministic character of the dynamics on the surviving set and permits the use of the change-of-variables formula for the transported density. This provides the mathematical basis for the measure transport constructed below and for the Lagrangian density identity used in Section~\ref{sec:existence}.

The ensemble evolution is constructed by transporting the restriction of the initial ensemble measure to the surviving set. For a Borel measure $\mu$ and a Borel set $\Omega$, the restriction $\mu|_\Omega$ is defined by $\mu|_\Omega(A):=\mu(A\cap\Omega)$. The pushforward of a measure $\mu$ under a measurable map $\chi$ is defined by $(\chi_\#\mu)(A):=\mu(\chi^{-1}(A))$. These operations permit the construction of the fiber dynamics for general particle ensembles, independently of whether they admit densities.

\begin{definition}[Fiber cocycle and mass defect]
\label{def:cocycle}
For an initial ensemble $\cP_s\in\cF$ and $t\ge s$, the \emph{fiber cocycle} is defined by
\begin{equation}
 F_{t,s}(\psi_s,\cP_s):=\bigl(\chi_{t,s}^{\psi_s}\bigr)_\#\bigl(\cP_s|_{\Omega_{t,s}(\psi_s)}\bigr).
 \label{eq:cocycle}
\end{equation}
The corresponding \emph{mass defect}\footnote{An alternative convention assigns terminating trajectories to an absorbing cemetery configuration \cite[Sect.~2.4]{teufel2005simple}.} is
\begin{equation}
 \delta_{t,s}(\psi_s,\cP_s):=\cP_s(\Ccfg)-F_{t,s}(\psi_s,\cP_s)(\Ccfg)
 =\cP_s(\Ccfg\setminus\Omega_{t,s}(\psi_s)).
 \label{eq:mass-defect}
\end{equation}
\end{definition}

By construction, the measure in the later fiber has total mass $F_{t,s}(\psi_s,\cP_s)(\Ccfg)=\cP_s(\Omega_{t,s}(\psi_s))\le1$, so the choice of sub-probability measures as the typical fiber ensures that the transport takes values in $\cF$. Since $\Omega_{s,s}=U_s$, the initial mass defect is $\delta_{s,s}=\cP_s(\Ccfg\setminus U_s)$, while the increment $\delta_{t,s}-\delta_{s,s}$ measures the initial ensemble mass associated with trajectories terminating by time $t$. The nesting of the surviving sets implies that the mass defect is nondecreasing in time.

For an initial ensemble admitting a density, $\D\cP_s=P_s\,\dOm$, the transported measure also admits a density $P_t$, by Corollary~\ref{cor:local-diffeo} and the change-of-variables formula. For almost every $q_0\in\Omega_{t,s}(\psi_s)$, this density satisfies
\begin{equation}
 P_t\bigl(\chi_{t,s}^{\psi_s}(q_0)\bigr)\det D_{q_0}\chi_{t,s}^{\psi_s}(q_0)=P_s(q_0),
 \label{eq:particle-density-jacobian}
\end{equation}
and $P_t$ vanishes almost everywhere outside the image of the surviving set. The measure and density formulations are thus consistent, while the former accommodates more general ensembles. The global existence theorem of Section~\ref{sec:existence} establishes sufficient conditions under which the mass defect vanishes for all forward times, thereby making conservation of ensemble mass a dynamical property of the subquantum fiber bundle. The mass defect characterizes the loss of particle trajectories, whereas the variation of the Born weight characterizes the net production or depletion of Born intensity by the source.

\begin{proposition}[Cocycle identity]
\label{prop:cocycle}
For every initial state $(\psi_s,\cP_s)\in\cE$ and $t\ge r\ge s$,
\begin{equation}
 F_{t,s}(\psi_s,\cP_s)=F_{t,r}\bigl(\phi_{r,s}\psi_s,\,F_{r,s}(\psi_s,\cP_s)\bigr).
 \label{eq:fiber-cocycle-identity}
\end{equation}
\end{proposition}
\begin{proof}
Let $\psi_r=\phi_{r,s}\psi_s$. By uniqueness and continuation of the characteristics, an initial configuration survives from $s$ to $t$ if and only if it survives from $s$ to $r$ and its image at time $r$ belongs to $\Omega_{t,r}(\psi_r)$. On the surviving set $\Omega_{t,s}(\psi_s)$, the flow maps therefore satisfy $\chi_{t,s}^{\psi_s}=\chi_{t,r}^{\psi_r}\circ\chi_{r,s}^{\psi_s}$. For any Borel set $A\subseteq\Ccfg$, the two successive measure transports assign to $A$ precisely the initial mass $\cP_s(\{q_0\in\Omega_{t,s}(\psi_s):\chi_{t,s}^{\psi_s}(q_0)\in A\})$, which equals $F_{t,s}(\psi_s,\cP_s)(A)$ by Eq.~\eqref{eq:cocycle}. This establishes the identity of the measures.
\end{proof}

The cocycle identity expresses the compatibility of the ensemble transport with the two-parameter evolution of the pilot wave. At equal times, however, $F_{s,s}(\psi_s,\cP_s)=\cP_s|_{U_s}$, so the identity operator is recovered only for ensembles satisfying $\cP_s(\Ccfg\setminus U_s)=0$. This motivates restricting the dynamics to the following admissible domain.

\begin{definition}[Admissible domain]
\label{def:admissible}
Let $U(\psi)$ denote the nodal complement of a pilot wave possessing the required spatially regular representative, with the singular set excluded when present. Among states for which $U(\psi)$ is defined, the \emph{admissible domain} consists of those satisfying $\cP(\Ccfg\setminus U(\psi))=0$; we denote this subset of the total space by $\cE_{\mathrm{adm}}$.
\end{definition}

\begin{proposition}[Process on the admissible domain]
\label{prop:admissible}
For every $(\psi_s,\cP_s)\in\cE_{\mathrm{adm}}$ and $t\ge s$, one has $F_{s,s}(\psi_s,\cP_s)=\cP_s$ and $(\phi_{t,s}\psi_s,F_{t,s}(\psi_s,\cP_s))\in\cE_{\mathrm{adm}}$.
\end{proposition}
\begin{proof}
Since $\Omega_{s,s}(\psi_s)=U_s$ and $\chi_{s,s}^{\psi_s}=\mathrm{id}_{U_s}$, Eq.~\eqref{eq:cocycle} gives $F_{s,s}(\psi_s,\cP_s)=\cP_s$ for every admissible initial state. Moreover, the transported measure is carried by $\chi_{t,s}^{\psi_s}(\Omega_{t,s}(\psi_s))\subseteq U_t$, so the resulting state remains admissible.
\end{proof}

The admissible domain is therefore an invariant subset of the total space and contains every ensemble absolutely continuous with respect to the Born intensity measure $\rho\,\dOm$. Together with the cocycle identity, this establishes the composition and identity laws underlying the skew-product process constructed below.

\begin{definition}[Skew-product process]
\label{def:skew}
The \emph{skew-product evolution} on the subquantum fiber bundle is the family of maps $\Phi_{t,s}:\cE\to\cE$, $t\ge s$, covering the base evolution through the relation $\pi\circ\Phi_{t,s}=\phi_{t,s}\circ\pi$. In the Sobolev-space product realization, it is given by
\begin{equation}
 \Phi_{t,s}(\psi_s,\cP_s):=\bigl(\phi_{t,s}\psi_s,\,F_{t,s}(\psi_s,\cP_s)\bigr).
 \label{eq:skew}
\end{equation}
The time parameters belong to the evolution maps rather than to the bundle coordinates.
\end{definition}

By Propositions~\ref{prop:cocycle} and \ref{prop:admissible}, together with the composition law of the base process, this evolution satisfies, for $t\ge r\ge s$,
\begin{equation}
 \Phi_{t,r}\circ\Phi_{r,s}=\Phi_{t,s},\qquad
 \Phi_{s,s}|_{\cE_{\mathrm{adm}}}=\mathrm{id}_{\cE_{\mathrm{adm}}}.
 \label{eq:skew-evolution-laws}
\end{equation}
The restriction to the invariant admissible domain therefore defines a two-parameter skew-product process in the sense of these evolution laws, without assuming joint continuity. The prescribed source $J$ selects the evolution on this fixed geometry and can break Born equivariance even when ensemble mass is conserved (Section~\ref{sec:defect}). In the Hamiltonian-domain realization, the admissible domain and fiber dynamics are understood along sourced solutions satisfying (A3), while the base process remains defined on all of $D(\hat H)$.

\subsection{Obstructions to global existence}

Having constructed the skew-product evolution on the subquantum fiber bundle, we can now examine what global existence means in this setting. The evolution of the pilot wave is global in time by Theorem~\ref{thm:base}, whereas the particle trajectories are defined on their respective maximal intervals of existence. The use of sub-probability measures allows the total-space evolution $\Phi_{t,s}$ to be defined for every $t\ge s$, even when some particle trajectories terminate in finite time. The global existence problem is therefore concerned with the preservation of ensemble mass throughout the evolution: under what conditions does the ensemble survive indefinitely without loss?

\begin{definition}[Global existence of the skew-product process]
\label{def:global}
The skew-product process is \emph{global from time} $s$ \emph{at} $(\psi_s,\cP_s)\in\cE$ if
\begin{equation}
 \delta_{t,s}(\psi_s,\cP_s)=0,\qquad t\ge s.
 \label{eq:global-mass-defect}
\end{equation}
Equivalently, $\cP_s$-almost every initial configuration $q_0$ belongs to $U_s$ and satisfies $T^+(s,q_0)=\infty$.
\end{definition}

This equivalence follows from Eq.~\eqref{eq:mass-defect} and the nesting of the surviving sets, by taking a countable sequence of times tending to infinity. Global existence thus implies conservation of the initial ensemble mass, irrespective of whether the initial ensemble is normalized. It is important to distinguish this measure-theoretic notion of global existence from the indefinite survival of every individual trajectory. Exceptional trajectories may terminate in finite time even in the source-free theory, as illustrated by the harmonic oscillator example in \cite{berndl1995global_existence}. The question addressed in Section~\ref{sec:existence} is whether the set of such configurations carries any mass under the initial ensemble.

What can prevent a particle trajectory from existing indefinitely? By Proposition~\ref{thm:fiber}, a characteristic with a finite maximal existence time must leave every compact subset of the space-time domain $G$. If the configuration remained bounded, separated from the singularities of the potential, and the Born intensity along the trajectory remained bounded away from zero, the solution could be continued beyond its maximal existence time. Consequently, at least one of these conditions must fail: along a sequence of times approaching the maximal existence time, the Born intensity tends to zero, the distance to a singularity of the potential tends to zero, or the configuration norm tends to infinity. These are the three possible obstructions to global existence identified in the conventional theory \cite{berndl1995global_existence,teufel2005simple}.

The first obstruction originates in the structure of the guidance equation itself. Since the velocity involves the ratio of the spatial gradient of the pilot wave to the wave itself, the guidance field may become singular near its nodes. A different obstruction arises at singularities of the potential, such as particle-coincidence configurations in Coulomb systems, where the spatial regularity required for the characteristic dynamics may fail. Finally, even in the absence of these two obstructions, local regularity of the guidance field does not exclude escape to infinity in a finite time. These considerations explain why the global existence argument must control the evolution of the Born intensity, the approach to singular configurations, and the length of particle trajectories.

The first-moment approach developed in \cite{teufel2005simple} provides a means of excluding these three events for almost every initial configuration by controlling the ensemble averages of appropriate quantities along the trajectories. In the conventional theory, Born equivariance connects these averages to spatial integrals involving the pilot wave and its current. The source-extended theory requires a different connection, since the Born intensity is no longer equivariant in general. Section~\ref{sec:existence} establishes this connection through the domination of the particle density by the Born intensity, thereby obtaining sufficient conditions for global existence of the subquantum ensemble.

\section{Hamiltonian Structure and the Born Section}
\label{sec:ham}

Section~\ref{sec:process} has established a geometrical formulation of the one-way coupling in the source-extended theory: the source drives the pilot wave, which in turn guides the particle ensemble. Can this asymmetric dynamics also be expressed in Hamiltonian form? We shall develop a sequential two-sector Hamiltonian formulation in which the guidance field determined by the wave sector enters the Hamiltonian governing the transport of the ensemble density as a prescribed input. The bundle also provides a natural statistical reference: the normalized Born measure defines a distinguished section over the nonzero pilot waves, whose invariance under the global source-free evolution expresses quantum equivariance. In the presence of a source, the normalized relative density introduced in Section~\ref{sec:theory} characterizes the ensemble's position relative to the Born section, whereas the unnormalized ratio $f=P/\rho$ provides the analytical link to the global existence theorem of Section~\ref{sec:existence}.

\subsection{Two-sector Hamiltonian formulation}
\label{sec:two-sector-hamiltonian}

The starting point is the Hamiltonian description of the pilot-wave dynamics. For wave fields $\psi\in D(\hat H)$ and a prescribed $L^2(\Ccfg)$-valued source $J$, the field Hamiltonian is
\begin{equation}
 H^J_t[\psi,\bar\psi]:=\int_\Ccfg\left(\bar\psi\hat H\psi+\bar J\psi+\bar\psi J\right)\dOm.
 \label{eq:HJ}
\end{equation}
The self-adjointness of $\hat H$ and the conjugate structure of the source terms ensure that the Hamiltonian is real-valued. For a variation $\psi+\epsilon\eta$ with $\eta\in D(\hat H)$ and real $\epsilon$, the first variation is $2\operatorname{Re}\langle\eta,\hat H\psi+J\rangle$. With $J$ held fixed, the conjugate-field derivative is thus $\delta H^J_t/\delta\bar\psi=\hat H\psi+J$, and the complex canonical equation $\im\hbar\,\partial_t\psi_J=\delta H^J_t/\delta\bar\psi_J$ reproduces the sourced Schr\"odinger equation~\eqref{eq:sourced-schrodinger}. Expressing the field Hamiltonian in the polar variables introduced in Section~\ref{sec:theory} gives
\begin{equation}
 H_t^J[\rho,S_J]=\int_\Ccfg\left[\sum_{i=1}^N\frac{\hbar^2|\nabla_i R_J|^2+\rho|\nabla_i S_J|^2}{2m_i}+V\rho+2R_J\Jpar\right]\dOm.
 \label{eq:HJ-polar}
\end{equation}
The kinetic term follows from the quadratic-form identity and the polar representation, and the source contribution from $\bar J\psi_J+\bar\psi_JJ=2R_J\Jpar$. For sufficiently regular fields and variations compactly supported in the regular nodal complement, with $J$ held fixed, the identities $\partial\Jpar/\partial S_J=\Jperp/\hbar$ and $\delta\rho=2R_J\delta R_J$ give the canonical equations $\partial_t\rho=\delta H_t^J/\delta S_J$ and $\partial_t S_J=-\delta H_t^J/\delta\rho$, reproducing Eqs.~\eqref{eq:rho-eq} and~\eqref{eq:S-eq}.

Once the base trajectory $\psi_t=\phi_{t,s}\psi_s$ has been determined, its guidance field becomes a prescribed time-dependent input to the particle sector. If the initial ensemble admits a density, Eq.~\eqref{eq:particle-density-jacobian} ensures that the transported measure has the representation $\D\cP_t=P_t\,\dOm$, without presupposing global existence; $P_t$ is in general a sub-probability density. To express its evolution in canonical form, we introduce a real auxiliary field $\lambda$ conjugate to $P$, using the ensemble-Hamiltonian formalism of \cite[Sec.~II.A, Eqs.~(1)--(2)]{hallreginatto2005}. The particle-sector Hamiltonian is
\begin{equation}
 K_t[P,\lambda]:=\int_{U_t}P\sum_{i=1}^Nv_i^{\psi_t}\cdot\nabla_i\lambda\,\dOm.
 \label{eq:K}
\end{equation}
The guidance field is held fixed in the functional variation. For sufficiently regular fields for which the integral is finite, compactly supported variations in $U_t$ give the Hamilton equation $\partial_tP=\delta K_t/\delta\lambda=-\sum_i\nabla_i\!\cdot(Pv_i^{\psi_t})$, reproducing the continuity equation~\eqref{eq:P-eq}, while $\partial_t\lambda=-\delta K_t/\delta P=-\sum_i v_i^{\psi_t}\cdot\nabla_i\lambda$ describes the transport of $\lambda$ along the same characteristics. Since $\lambda$ does not enter the evolution equation for $P$, its role is to provide a canonical representation of the ensemble dynamics. For general ensemble measures $\cP$, the evolution remains defined by the measure transport of Section~\ref{sec:process}, without introducing an additional conjugate variable into the bundle.

The distinction between the two Hamiltonians reflects the asymmetry of the underlying dynamics. If the guidance velocity in the particle Hamiltonian were expressed in terms of the phase of the pilot wave and the two Hamiltonians were added on a canonical product phase space, variation with respect to the phase at fixed $\rho$, with compactly supported variations in $U_t$, would introduce the additional term
\begin{equation}
 \frac{\delta K_t}{\delta S_J}=-\sum_{i=1}^N\frac{1}{m_i}\nabla_i\!\cdot(P\nabla_i\lambda)
 \label{eq:canonical-back-reaction}
\end{equation}
into the continuity equation for the Born intensity. The particle ensemble would thereby act back on the pilot wave. More generally, on a product of connected open canonical domains with the standard nondegenerate canonical product Poisson bracket, if the field-sector equations derived from a differentiable Hamiltonian are independent of the particle variables, the Hamiltonian separates into a sum of field and particle contributions. This follows by subtracting the Hamiltonian evaluated at two different particle states: the difference has vanishing functional derivative with respect to the field variables and is therefore independent of them. The resulting unrestricted canonical dynamics cannot express the one-way coupling of the two sectors.\footnote{A restricted realization is possible on the invariant subspace $\lambda=0$: there the added particle Hamiltonian and its field variations vanish, while its variation with respect to $\lambda$ still generates the continuity equation for $P$.}

These considerations motivate the sequential Hamiltonian formulation adopted here. The field sector evolves under the Hamiltonian~\eqref{eq:HJ}, determining the base trajectory of the bundle, while the particle Hamiltonian~\eqref{eq:K} receives the resulting guidance field as a prescribed time-dependent input and generates the ensemble transport. The two-sector formulation is thus the Hamiltonian counterpart of the skew-product evolution developed in Section~\ref{sec:process}.

\subsection{The Born section and equivariance}
\label{sec:defect}

The subquantum fiber bundle provides a natural geometrical interpretation of quantum equilibrium. For every nonzero pilot wave, the normalized Born intensity defines a probability measure belonging to the fiber over that wave. We introduce the Born measure
\begin{equation}
 \sigma(\psi):=\frac{|\psi|^2}{\|\psi\|_{L^2}^2}\,\dOm,\qquad\psi\in\cB\setminus\{0\}.
 \label{eq:born-section}
\end{equation}
The map $\psi\mapsto(\psi,\sigma(\psi))$ defines the \emph{Born section} of the bundle over the nonzero pilot waves, with $\sigma(\psi_t)=\sigma_t=\tilde\rho(t)\,\dOm$. The Born section represents structural equilibrium, while full quantum equilibrium is its restriction to waves of unit $L^2$ norm, $\NB=1$. Equations~\eqref{eq:NB-evolution} and~\eqref{eq:ftilde-transport} show how the source can change $\NB$ while preserving structural equilibrium. The section is continuous in the product realization of Section~\ref{sec:process}, since convergence in the wave space implies convergence in $L^2$, and hence $L^1$ convergence of the normalized Born intensities and narrow convergence of their measures. Moreover, the section takes values in the admissible domain of Definition~\ref{def:admissible}, since the Born measure assigns zero mass to the nodal set and to the Lebesgue-null singular set when present.

In conventional source-free de Broglie--Bohm theory, preservation of the Born distribution is the property of quantum equivariance \cite{durr1992quantum_equilibrium}, with almost-everywhere global existence of the trajectories under suitable hypotheses established in \cite{berndl1995global_existence}. Within the present formulation, the normalized relative density is conserved along the surviving characteristics by Eq.~\eqref{eq:ftilde-transport}. An ensemble initially on the Born section therefore agrees with the normalized Born density on the image of the surviving set. When global existence holds for this ensemble, conservation of its unit mass extends this equality to the entire configuration space. Quantum equivariance is thus expressed geometrically in our bundle formulation as invariance of the Born section under the skew-product evolution.

In the presence of a source, invariance of the Born section is no longer guaranteed, even when the ensemble is transported globally. For transported ensembles admitting a density, the normalized relative density $\tilde f$ of Section~\ref{sec:theory} is the Radon--Nikodym derivative of $\cP_t$ with respect to $\sigma_t$ \cite{folland1999real}. Integrating Eq.~\eqref{eq:ftilde-transport} along a surviving characteristic on an interval where the Born weight is positive gives
\begin{equation}
 \tilde f(q(t),t)=\tilde f(q(s),s)\exp\!\left[\int_s^t\bigl(\avg{\Gamma}{\tilde\rho}(\tau)-\Gamma(q(\tau),\tau)\bigr)\,\D\tau\right].
 \label{eq:f-exact}
\end{equation}
For an ensemble initially on the Born section, $\tilde f$ remains unity along surviving trajectories when $\Gamma$ equals its Born average almost everywhere in time along $\cP_s$-almost every trajectory. Together with conservation of ensemble mass, this yields invariance of the Born section on the interval in question. The distinction between this invariance and global existence is illustrated in Section~\ref{sec:exist-conseq}.

Whereas the normalized relative density describes the position of the ensemble relative to the Born section, the unnormalized ratio $f=P/\rho$ provides the analytical link to global existence. Its Lagrangian transport law~\eqref{eq:f-transport} permits the ensemble density to be bounded in terms of the Born intensity under a one-sided condition on the source. The following section develops this comparison into a sufficient criterion for global existence of the fiber dynamics.

\section{Global Existence of the Fiber Flow}
\label{sec:existence}

The skew-product evolution constructed in Section~\ref{sec:process} defines ensemble transport for all forward times, but allows the ensemble mass to decrease when particle trajectories terminate in finite time. Under what conditions does this evolution preserve the total mass of the initial ensemble? We shall establish sufficient conditions for global existence in the sense of Definition~\ref{def:global}, under which the mass defect vanishes and almost every initial configuration with respect to the initial ensemble measure gives rise to a trajectory existing for all forward times. The analysis accommodates both regular and singular potentials, including Coulomb systems, within a common Hamiltonian-domain setting.

The proof develops the first-moment approach to conventional Bohmian dynamics introduced in \cite{teufel2005simple}. Approach to a node is controlled by the total variation of the logarithm of the Born intensity along the trajectory, escape to infinity by the trajectory length, and approach to a potential singularity by an integral that bounds the total variation of the logarithmic distance to the singular set. Finiteness of the ensemble averages of these quantities over any finite time interval, with integration stopped at trajectory termination, excludes finite-time breakdown for almost every initial configuration with respect to the initial ensemble measure.

In conventional Bohmian dynamics, partial equivariance on the image of the surviving trajectories allows these expectations to be expressed in terms of spatial and temporal integrals involving the pilot wave. In the source-extended theory, the corresponding role is played by domination of the ensemble density by the Born intensity. The central step is to derive this domination from the exact Jacobian identity~\eqref{eq:jacobian} and a one-sided bound on the source rate for initially Born-dominated ensembles, before global existence has been established. The existence problem is thereby reduced to obtaining suitable integrability estimates for the evolving pilot wave, which we establish using energy estimates and, for singular potentials, Hardy's inequality.

We state the hypotheses and main theorem in Section~\ref{sec:exist-setting}, develop the domination and first-moment criterion in Section~\ref{sec:exist-criterion}, and verify the criterion in Section~\ref{sec:exist-verify}. Section~\ref{sec:exist-sources} examines classes of compatible sources and a weaker trajectory-wise source condition, while Section~\ref{sec:exist-conseq} demonstrates that global existence need not imply invariance of the Born section.

\subsection{Hypotheses and the main theorem}
\label{sec:exist-setting}

We carry out the existence analysis in mass-scaled coordinates $y_i=\sqrt{m_i}\,x_i$. Writing $A$ for this linear transformation and $a=\det A>0$, we transform the pilot wave and source by the unitary dilation $\psi'_J(y,t)=a^{-1/2}\psi_J(A^{-1}y,t)$ and $J'(y,t)=a^{-1/2}J(A^{-1}y,t)$, while the ensemble density transforms as $P'(y,t)=a^{-1}P(A^{-1}y,t)$. The guidance field transforms as $v'(y,t)=Av(A^{-1}y,t)$, so trajectory existence is unchanged. The relative density $f$ and source ratio $J/\psi_J$ are unchanged at corresponding points wherever defined. The potential becomes $V\circ A^{-1}$, its relative form bound with respect to the free Hamiltonian is preserved, and the affine singular sets retain their codimensions. Relabeling the scaled coordinates as $x$, we write the free Hamiltonian as $\hat H_0=-\frac{\hbar^2}{2}\Delta$ on $L^2(\mathbb R^d)$, so that the guidance field satisfies $|v|\le\hbar|\nabla\psi_J|/|\psi_J|$.

To accommodate both regular and singular potentials, we employ the Hamiltonian-domain realization of the wave space discussed in Section~\ref{sec:process}, taking the base to be $D(\hat H)$ equipped with its graph norm. This is again a Hilbert space, so the global trivialization of the bundle follows by the same argument. Since the unitary propagator commutes with $\hat H$, it restricts to a strongly continuous group on $D(\hat H)$ with the graph norm. Under hypothesis (A2) below, the Duhamel formula consequently defines a global continuous base evolution in this space. The additional spatial and temporal regularity required for the characteristic dynamics is supplied by hypothesis (A3).

Throughout this section, an unsubscripted norm denotes the $L^2(\mathbb R^d)$ norm, with the usual componentwise extension to vector fields. The graph norm defined in the proof of Theorem~\ref{thm:base} is thus $\|u\|_{D(\hat H)}^2=\|u\|^2+\|\hat Hu\|^2$. Sobolev and mixed space-time norms retain their explicit subscripts.

The singular set is either empty or a finite union $\mathcal Z=\bigcup_{l=1}^m\mathcal Z_l$ of affine subspaces of codimension at least three. This includes Coulomb interactions, with singularities at particle--particle or particle--nucleus coincidence configurations \cite[Sec.~2.2]{teufel2005simple}, \cite[Cor.~3.2]{berndl1995global_existence}. We denote the regular configuration space by $\Ccfg_{\mathcal Z}=\Ccfg\setminus\mathcal Z$ and define $\operatorname{dist}_l(x)\coloneqq\inf_{y\in\mathcal Z_l}|x-y|$, the Euclidean distance in the mass-scaled coordinates. The codimension requirement enters the Hardy estimate~\eqref{eq:hardy-moment-estimate}. The space-time guidance domain $G$ and its time slices $G_t=U_t$ are understood as in Section~\ref{sec:process}, with the singular set excluded. Taking the origin of time at the initial state, with the corresponding shift of the prescribed source, we abbreviate $T^+(q_0):=T^+(0,q_0)$, $\Omega_t:=\Omega_{t,0}(\psi_0)$ and $\chi_t:=\chi_{t,0}^{\psi_0}$ for the maximal forward existence time, surviving set and characteristic flow, respectively. The hypotheses of the existence theorem concern the Hamiltonian and the regularity of the sourced pilot wave, the initial particle ensemble, and the rate of depletion of Born intensity by the source.

\begin{enumerate}
\item[(A1)] \emph{Potential.} The real, time-independent potential $V=V_1+V_2$ is continuous on $\Ccfg_{\mathcal Z}$, with real measurable components $V_1\ge-c_V$ and $V_2$ relatively form-bounded with respect to $\hat H_0$. More precisely, $|\int_{\Ccfg} V_2|u|^2\,\dOm|\le\vartheta\frac{\hbar^2}{2}\|\nabla u\|^2+\beta\|u\|^2$ for all $u\in H^1(\Ccfg)$, with $0\le\vartheta<1$ and $c_V,\beta\ge0$. By the KLMN theorem \cite[Thm.~X.17]{reed1975functional_2}, the form sum $\hat H_0+V$ defines the self-adjoint Hamiltonian $\hat H$ with quadratic form domain $Q(\hat H)=\{u\in H^1(\Ccfg):\int_{\Ccfg}(V_1+c_V)|u|^2\,\dOm<\infty\}$.
\item[(A2)] \emph{Data.} $\psi_0\in D(\hat H)$ and $J\in L^1_{\mathrm{loc}}(\mathbb R;D(\hat H))$, where the source is locally Bochner integrable in the Hamiltonian domain equipped with its graph norm.
\item[(A3)] \emph{Regularity.} The Duhamel solution admits a representative for which $\psi_J$, $\nabla\psi_J$, $\nabla^2\psi_J$ and $\partial_t\psi_J$ are jointly continuous on $\Ccfg_{\mathcal Z}\times\mathbb R$. The source $J$ is continuous there, and the sourced Schr\"odinger equation~\eqref{eq:sourced-schrodinger} holds pointwise.
\item[(A4)] \emph{Initial ensemble.} The initial ensemble measure $\cP_0=P_0\,\dOm$ admits a probability density $P_0$ satisfying $P_0\le C_0\rho_0$ almost everywhere, where $\rho_0:=\rho(\cdot,0)$ and $0<C_0<\infty$. Equivalently, $P_0=f_0\rho_0$ with $0\le f_0\le C_0$ almost everywhere.
\item[(A5)] \emph{One-sided source bound.} There is $M\ge0$ such that $\operatorname{Im}(\bar\psi_J J)\ge-M|\psi_J|^2$ on $\Ccfg_{\mathcal Z}\times\mathbb R$; equivalently, $\Gamma\ge-2M/\hbar$ on $G$.
\end{enumerate}

Hypotheses (A1)--(A3) provide the functional-analytic and regularity conditions required for the wave evolution and the induced characteristic dynamics. In particular, the relative form bound in (A1) allows the kinetic energy to be controlled by estimates on the Hamiltonian, while (A2) permits control of the temporal derivative of the Born intensity. Lemma~\ref{lem:regularity} gives sufficient conditions for (A3) for the regular and singular potentials covered by Corollary~\ref{cor:global-cases}.

The remaining two hypotheses govern the comparison between the particle ensemble and the Born intensity. Hypothesis (A4) ensures that this comparison is initially bounded and the ensemble is admissible, whereas (A5) controls its subsequent evolution by restricting the source-induced depletion rate of Born intensity. Together, these conditions provide the finite-time domination constant $F_T:=C_0e^{2MT/\hbar}$ underlying the global existence theorem.

\begin{theorem}[Global existence for the sourced fiber flow]
\label{thm:global}
Assume (A1)--(A5). Then for $\cP_0$-almost every initial configuration $q_0\in G_0$, the trajectory exists for all forward time. Equivalently, for every finite $T>0$,
\begin{equation}
 \cP_0\bigl(\{q_0\in G_0:T^+(q_0)\le T\}\bigr)=0.
 \label{eq:global-null-set}
\end{equation}
Consequently, the skew-product process is global from time $0$ at $(\psi_0,\cP_0)$ in the sense of Definition~\ref{def:global}. For every $t\ge0$, the transported ensemble $\cP_t=F_{t,0}(\psi_0,\cP_0)=P_t\,\dOm$ is a probability measure whose density satisfies $0\le P_t\le C_0e^{2Mt/\hbar}\rho(\cdot,t)$ almost everywhere.
\end{theorem}

The proof is given at the end of Section~\ref{sec:exist-verify}. The theorem establishes probability-preserving ensemble transport even when the source changes the Born weight $\NB$. Condition (A5) limits the local depletion of Born intensity without imposing an upper bound on the source rate $\Gamma$. The ensemble density remains controlled by the Born intensity, even though the normalized Born measure need not be equivariant (Section~\ref{sec:exist-conseq}).

When $J=0$, the Born-null exceptional sets in the conventional existence results \cite{berndl1995global_existence,teufel2005simple} are also null for initial ensembles absolutely continuous with respect to the initial Born measure. The present theorem incorporates source-free nonequilibrium into the bundle dynamics and extends global existence to the sourced regime under (A1)--(A5). For an initially normalized wave and $P_0=\rho_0$ with $J=0$, conservation of the relative density $f$ recovers Born equivariance. The role of the one-sided source condition (A5), including its implications near nodal sets and the classes of sources satisfying it, is examined in Section~\ref{sec:exist-sources}.

\begin{corollary}[Regular and singular potentials]
\label{cor:global-cases}
Assume (A4) and (A5), and either of the following:
\begin{enumerate}
\item[(a)] $\mathcal Z=\emptyset$, $V\in W^{k,\infty}(\mathbb{R}^d)$ is real with $k>d/2+2$, $\psi_0\in H^k$ and $J\in C(\mathbb{R};H^k)$.
\item[(b)] (A1) holds with $\mathcal Z\neq\emptyset$ and $V\in C^\infty(\Ccfg_{\mathcal Z})$, $\psi_0\in C^\infty(\hat H):=\bigcap_{n\ge1}D(\hat H^n)$ and $J\in C(\mathbb{R};C^\infty(\hat H))$, where $C^\infty(\hat H)$ is equipped with the Fr\'echet topology of the graph norms of $\hat H^n$.
\end{enumerate}
Then the conclusion of Theorem~\ref{thm:global} holds.
\end{corollary}
\begin{proof}
In case (a), the boundedness of $V$ implies (A1), while $H^k\subset D(\hat H)$ gives (A2). As established in Section~\ref{sec:process}, (B1) follows from $V\in W^{k,\infty}$, so (A3) follows from the regularity lemma in \ref{app:regularity}, part (a). In case (b), (A2) follows from the smooth-vector hypothesis, and (A3) follows from part (b) of the same lemma.
\end{proof}

The Coulomb interactions described above are relatively form-bounded with respect to the free Hamiltonian with arbitrarily small relative bound \cite[Cor.~3.2 and subsequent discussion]{berndl1995global_existence}. Case (b) therefore covers Coulomb systems, with the regularity of the pilot wave supplied by the smooth-vector conditions on the initial wave and the source.

\subsection{Born domination and the first-moment criterion}
\label{sec:exist-criterion}

The first-moment argument in \cite[Theorem~1]{teufel2005simple} relies on partial equivariance of the Born measure, owing to the divergence-free space-time current. In the source-extended theory, the corresponding current $(\rho,\rho v)$ has divergence $\Gamma\rho$. Under (A3), the sourced continuity equation~\eqref{eq:rho-eq} holds classically on $G$, with $v:=v^{\psi_J}$ and $\Gamma\in C(G)$ given by Eq.~\eqref{eq:gamma}. The local flow results of Section~\ref{sec:process} also apply, since $v$ and $D_xv$ are continuous on $G$. We derive a Lagrangian identity that replaces partial equivariance by domination of the transported ensemble density by the Born intensity on the surviving flow.

\begin{proposition}[Lagrangian density identity]
\label{prop:jacobian}
Assume (A3). For $t\ge0$ and $q_0\in\Omega_t$, the Jacobian determinant $\det D\chi_t(q_0)$ of the characteristic flow is positive and satisfies
\begin{equation}
 \rho(\chi_t(q_0),t)\,\det D\chi_t(q_0)=\rho(q_0,0)\exp\Bigl[\int_0^t\Gamma(\chi_s(q_0),s)\,\D s\Bigr].
 \label{eq:jacobian}
\end{equation}
If the initial ensemble has density $P_0=f_0\rho_0$, the transported ensemble $\cP_t=F_{t,0}(\psi_0,\cP_0)$ admits a density $P_t=f_t\rho(\cdot,t)$, where
\begin{equation}
 f_t(\chi_t(q_0))=f_0(q_0)\exp\Bigl[-\int_0^t\Gamma(\chi_s(q_0),s)\,\D s\Bigr]
 \label{eq:density-identity}
\end{equation}
for almost every $q_0\in\Omega_t$. Both $P_t$ and $f_t$ are extended by zero outside $\chi_t(\Omega_t)$. Under (A4) and (A5), $0\le f_t\le C_0e^{2Mt/\hbar}$ almost everywhere.
\end{proposition}
\begin{proof}
Applying Liouville's formula \cite[Chap.~IV, Thm.~1.2]{hartman1964ode} to the variational equation in Corollary~\ref{cor:local-diffeo}, we have $\frac{\D}{\D t}\det D\chi_t=(\nabla\!\cdot v)(\chi_t,t)\det D\chi_t$, with $\det D\chi_0=1$, so the determinant remains positive. Combining this identity with the chain rule and \eqref{eq:rho-eq} gives
\begin{equation}
 \frac{\D}{\D t}\bigl[\rho(\chi_t,t)\det D\chi_t\bigr]=\Gamma(\chi_t,t)\,\rho(\chi_t,t)\det D\chi_t.
 \label{eq:jacobian-differential}
\end{equation}
Integrating this equation yields \eqref{eq:jacobian}. The transported density satisfies the change-of-variables identity~\eqref{eq:particle-density-jacobian}. Substituting $P_0=f_0\rho_0$ into that identity and using \eqref{eq:jacobian} gives \eqref{eq:density-identity}. Finally, the lower bound on $\Gamma$ in (A5) implies the stated estimate for $f_t$.
\end{proof}

The Jacobian identity extends the Lagrangian transport law \eqref{eq:f-transport} to the absolutely continuous ensembles considered here. In conjunction with the one-sided source bound, it controls the transported density throughout the surviving part of the flow, before global existence has been established. This control allows us to estimate ensemble averages along trajectories in terms of integrals against the Born intensity.

\begin{lemma}[Born domination]
\label{lem:domination}
Assume (A3)--(A5). For $0\le t\le T$ and every Borel function $h:G_t\to[0,\infty]$,
\begin{equation}
 \int_{\Omega_t}P_0(q_0)\,h(\chi_t(q_0))\,\D q_0=\int_{G_t}P_t(x)\,h(x)\,\dOm\le F_T\int_{G_t}\rho(x,t)\,h(x)\,\dOm.
 \label{eq:domination}
\end{equation}
\end{lemma}
\begin{proof}
The equality follows from the pushforward definition~\eqref{eq:cocycle}, and the inequality from Proposition~\ref{prop:jacobian} and its bound $f_t\le F_T$ on $[0,T]$.
\end{proof}

The domination estimate applies to the sub-probability measures generated by the fiber cocycle, allowing us to control the expected variation of quantities whose divergence signals finite-time breakdown of the characteristics. Define, for $q_0\in G_0$ and the trajectory $q(t)=\chi_t(q_0)$, with $T_q:=\min(T,T^+(q_0))$, the three path quantities
\begin{align}
 \mathcal L_\rho(q_0)&:=\int_0^{T_q}\Bigl|\frac{\D}{\D t}\log\rho(q(t),t)\Bigr|\D t=\int_0^{T_q}\frac{|\matD\rho/\matD t|}{\rho}(q(t),t)\,\D t,\label{eq:path-rho-variation}\\
 \mathcal L_\infty(q_0)&:=\int_0^{T_q}|v(q(t),t)|\,\D t,\label{eq:path-length}\\
 \mathcal L_l(q_0)&:=\int_0^{T_q}\frac{|v(q(t),t)|}{\operatorname{dist}_l(q(t))}\,\D t,\qquad l=1,\dots,m,\label{eq:path-singular-variation}
\end{align}
Here $\matD\rho/\matD t$ is the material derivative of the Born intensity, and $\operatorname{dist}_l$ is the distance to $\mathcal Z_l$ defined in Section~\ref{sec:exist-setting}. The first two quantities measure the total variation of $\log\rho$ and the length of the trajectory, respectively. The third, present only for singular potentials, bounds the total variation of the logarithmic distance from each singular subspace. The conditions below are whole-domain forms of the current-integrability conditions in \cite[Theorem~1]{teufel2005simple}, using the full speed $|v|$ in (E2) and (E3) and the domination estimate of Lemma~\ref{lem:domination} in place of partial equivariance.

\begin{theorem}[Dominated first-moment criterion]
\label{thm:TT}
Assume (A3)--(A5), let $0<T<\infty$, and suppose
\begin{align}
 &\int_0^T\!\!\int_{G_t}\Bigl|\frac{\matD\rho}{\matD t}\Bigr|\,\dOm\,\D t<\infty, \tag{E1}\label{eq:E1}\\
 &\int_0^T\!\!\int_{G_t}\rho\,|v|\,\dOm\,\D t<\infty, \tag{E2}\label{eq:E2}\\
 &\int_0^T\!\!\int_{G_t}\frac{\rho\,|v|}{\operatorname{dist}_l}\,\dOm\,\D t<\infty\quad\text{for each }l=1,\dots,m. \tag{E3}\label{eq:E3}
\end{align}
Condition (E3) is omitted when $\mathcal Z=\emptyset$. Then $\cP_0(\{q_0\in G_0:T^+(q_0)\le T\})=0$. Consequently, $\cP_0(\Omega_t)=1$ for every $t\in[0,T]$, and the transported ensemble $\cP_t=F_{t,0}(\psi_0,\cP_0)$ is a probability measure with density $0\le P_t\le F_T\rho(\cdot,t)$ almost everywhere.
\end{theorem}
\begin{proof}
By Proposition~\ref{thm:fiber}, the domain of surviving trajectories is relatively open and the trajectory map is continuous there. The maximal existence time is therefore lower semicontinuous, and the stopped integrands defining the path quantities, extended by zero outside this domain, are nonnegative Borel functions. Tonelli's theorem \cite[Thm.~2.37]{folland1999real} and Lemma~\ref{lem:domination} give
\begin{equation}
 \int_{G_0}\mathcal L_\rho\,\D\cP_0=\int_0^T\!\!\int_{\Omega_t}\frac{|\matD\rho/\matD t|}{\rho}(\chi_t(q_0),t)\,\D\cP_0\,\D t\le F_T\int_0^T\!\!\int_{G_t}\Bigl|\frac{\matD\rho}{\matD t}\Bigr|\dOm\,\D t<\infty.
 \label{eq:rho-path-expectation}
\end{equation}
The same argument with (E2) and (E3) shows that all the path quantities are finite $\cP_0$-almost everywhere.

Suppose that a trajectory with finite path quantities terminates at $T^+:=T^+(q_0)\le T$. Since $\mathcal L_\infty<\infty$, its finite length makes $q(t)$ Cauchy as $t\uparrow T^+$, with a finite limit $q^*$. For each singular subspace, $|\nabla\operatorname{dist}_l|=1$ off $\mathcal Z_l$, and integration of the logarithmic-distance derivative gives $\operatorname{dist}_l(q(t))\ge\operatorname{dist}_l(q_0)e^{-\mathcal L_l}>0$. Hence $q^*\in\Ccfg_{\mathcal Z}$. Likewise, $\rho(q(t),t)\ge\rho(q_0,0)e^{-\mathcal L_\rho}>0$. By continuity, $(q^*,T^+)\in G$, contradicting maximality by Proposition~\ref{thm:fiber}.

Thus the finite-time termination set is $\cP_0$-null. As (A4) makes $\cP_0$ a probability measure carried by $G_0$, we have $\cP_0(\Omega_t)=1$ for $t\in[0,T]$. By Eq.~\eqref{eq:cocycle}, the fiber cocycle preserves this mass, and Lemma~\ref{lem:domination} gives the density bound.
\end{proof}

\subsection{Verification of the criterion}
\label{sec:exist-verify}

The verification of conditions (E1)--(E3) requires control of the norm, kinetic energy and temporal derivative of the sourced pilot wave. Although its energy need not be conserved, the commutation of the Hamiltonian with its unitary propagator allows us to obtain the required a priori estimates directly from the Duhamel representation and the relative form bound on the potential.

\begin{lemma}[A priori bounds]
\label{lem:apriori}
Assume (A1) and (A2). The Duhamel solution is continuous in the graph norm of the Hamiltonian and locally absolutely continuous as an $L^2$-valued function. For every $0<T<\infty$,
\begin{align}
 &\sup\|\psi_J\|\le\|\psi_0\|+\hbar^{-1}\|J\|_{L^1(0,T;L^2)},\label{eq:psi-bound}\\
 &\sup\|\hat H\psi_J\|\le\|\hat H\psi_0\|+\hbar^{-1}\|\hat HJ\|_{L^1(0,T;L^2)},\label{eq:Hpsi-bound}\\
 &\sup\|\nabla\psi_J\|^2\le\frac{2}{(1-\vartheta)\hbar^2}\Bigl(\sup\|\psi_J\|\,\sup\|\hat H\psi_J\|+(\beta+c_V)\sup\|\psi_J\|^2\Bigr),\label{eq:grad-bound}
\end{align}
where all suprema are over $[0,T]$. Moreover, $\im\hbar\,\partial_t\psi_J=\hat H\psi_J+J$ holds in $L^2$ for almost every $t$, and $\int_0^T\|\partial_t\psi_J\|\,\D t<\infty$.
\end{lemma}
\begin{proof}
The propagator commutes with the Hamiltonian and is strongly continuous in the graph norm of $D(\hat H)$. Thus (A2) makes the Duhamel solution~\eqref{eq:duhamel} graph-norm continuous. Unitarity applied to this representation and to its image under $\hat H$ gives \eqref{eq:psi-bound} and \eqref{eq:Hpsi-bound}.

For $u\in D(\hat H)$, the relative form bound in (A1) and $V_1\ge-c_V$ give $\langle u,\hat Hu\rangle\ge(1-\vartheta)\frac{\hbar^2}2\|\nabla u\|^2-(\beta+c_V)\|u\|^2$. Combining this with $\langle u,\hat Hu\rangle\le\|u\|\,\|\hat Hu\|$ by the Cauchy--Schwarz inequality and taking the supremum over $[0,T]$ yields \eqref{eq:grad-bound}.

Finally, the interaction-picture wave $U(-t)\psi_J(t)=\psi_0-\frac\im\hbar\int_0^t U(-\tau)J(\tau)\,\D\tau$ is locally absolutely continuous in the graph norm. Returning to $\psi_J(t)$ gives local absolute continuity in $L^2$, since $\|(U(t)-U(s))u\|\le\hbar^{-1}|t-s|\,\|\hat Hu\|$ for $u\in D(\hat H)$ and the interaction-picture wave is locally bounded in the graph norm. The product rule then gives the sourced Schr\"odinger equation in $L^2$ for almost every time, with $\int_0^T\|\partial_t\psi_J\|\,\D t\le\hbar^{-1}(T\sup\|\hat H\psi_J\|+\|J\|_{L^1(0,T;L^2)})<\infty$ by \eqref{eq:Hpsi-bound}.
\end{proof}

The kinetic-energy estimate is based on the relative form bound used in \cite[Cor.~3.2]{berndl1995global_existence}, while the Duhamel estimates account for the sourced evolution of the pilot wave. Together, these bounds provide the control required to verify the first-moment conditions.

\begin{proposition}[Verification of the first-moment conditions]
\label{prop:verify-E}
Assume (A1)--(A3). Then (E1), (E2) and, when $\mathcal Z\ne\emptyset$, (E3) hold on every finite time interval $[0,T]$, $T>0$.
\end{proposition}
\begin{proof}
By Lemma~\ref{lem:regularity}(c), the classical spatial and temporal derivatives can be estimated using the $L^2$ bounds of Lemma~\ref{lem:apriori}. Since $|v|\le\hbar|\nabla\psi_J|/|\psi_J|$ on $G$, differentiation of the Born intensity and the Cauchy--Schwarz inequality yield, for almost every time,
\begin{equation}
 \int_{G_t}\Bigl|\frac{\matD\rho}{\matD t}\Bigr|\dOm\le2\|\psi_J\|\,\|\partial_t\psi_J\|+2\hbar\|\nabla\psi_J\|^2,\qquad
 \int_{G_t}\rho|v|\,\dOm\le\hbar\|\psi_J\|\,\|\nabla\psi_J\|.
 \label{eq:first-moment-estimates}
\end{equation}
Integrating over $[0,T]$ and using Lemma~\ref{lem:apriori} establishes (E1) and (E2).

When $\mathcal Z\ne\emptyset$, we must additionally verify (E3). Since $\mathcal Z_l$ has codimension at least three, we can choose three orthonormal normal coordinates $z\in\mathbb R^3$ (centered on the subspace), with $|z|\le\operatorname{dist}_l$. Applying the three-dimensional Hardy inequality \cite[p.~169]{reed1975functional_2} in these coordinates and integrating over the others gives $\|\phi/\operatorname{dist}_l\|\le2\|\nabla\phi\|$ for every $\phi\in H^1(\mathbb R^d)$ by density, as in \cite[Eq.~(25)]{berndl1995global_existence} for codimension three. Applying it to $\psi_J(t)\in H^1(\mathbb{R}^d)$, we obtain
\begin{equation}
 \int_{G_t}\frac{\rho|v|}{\operatorname{dist}_l}\,\dOm\le\hbar\Bigl\|\frac{\psi_J}{\operatorname{dist}_l}\Bigr\|\,\|\nabla\psi_J\|\le2\hbar\|\nabla\psi_J\|^2,
 \label{eq:hardy-moment-estimate}
\end{equation}
and the kinetic-energy bound \eqref{eq:grad-bound} establishes (E3).
\end{proof}

The normal-coordinate Hardy estimate is the step in which the codimension of the singular set enters the existence argument, and it includes the coincidence singularities of Coulomb systems. The analytical hypotheses (A1)--(A3) thus establish the required first-moment conditions. Combining these estimates with the ensemble domination supplied by (A4) and (A5) completes the global existence argument.

\begin{proof}[Proof of Theorem~\ref{thm:global}]
By Proposition~\ref{prop:verify-E}, the first-moment conditions hold for every finite $T>0$. Theorem~\ref{thm:TT} therefore gives $\cP_0(\{q_0\in G_0:T^+(q_0)\le T\})=0$. Taking the countable union over positive integers $T$ establishes almost-sure global existence.

Since the initial ensemble is carried by $G_0$ under (A4), the surviving sets $\Omega_t$ have full initial ensemble measure for every $t\ge0$. Hence the mass defect $\delta_{t,0}(\psi_0,\cP_0)$ vanishes, establishing globality of the skew-product process in the sense of Definition~\ref{def:global}. The transported ensemble is a probability measure, and its density satisfies the bound in Theorem~\ref{thm:global} by Proposition~\ref{prop:jacobian}.
\end{proof}

\subsection{Sources compatible with the one-sided bound}
\label{sec:exist-sources}

The one-sided condition (A5) expresses a compatibility requirement between the prescribed source $J$ and the pilot wave $\psi_J$ generated by it. On $G$, it reads $\operatorname{Im}(J/\psi_J)\ge-M$, without directly constraining $\operatorname{Re}(J/\psi_J)$. Although the ratio is defined away from the nodes, (A5) in its original form has implications for the behavior of $J$ at certain nodal configurations.

\begin{proposition}[Source at simple vortex nodes]
\label{prop:simple-node}
Assume (A5). Suppose $\psi_J(\cdot,t)$ is differentiable at a node $x^*\in\Ccfg_{\mathcal Z}$ and the spatial gradients $\nabla\operatorname{Re}\psi_J$ and $\nabla\operatorname{Im}\psi_J$ are linearly independent there. If $J(\cdot,t)$ is continuous at $x^*$, then $J(x^*,t)=0$.
\end{proposition}
\begin{proof}
By (A5), the function $\operatorname{Im}(\bar\psi_JJ)+M|\psi_J|^2$ at fixed time is nonnegative and vanishes at $x^*$. Since $\psi_J$ is differentiable and vanishes at $x^*$ while $J$ is continuous there, the first-order term of the function is $\operatorname{Im}(\overline{D_x\psi_J(x^*,t)(x-x^*)}\,J(x^*,t))$. Its directional derivative at this minimum is zero for every $u\in\mathbb R^d$, giving $\operatorname{Im}(\overline{D_x\psi_J(x^*,t)u}\,J(x^*,t))=0$. The linear independence of the gradients implies that the real-linear map $u\mapsto D_x\psi_J(x^*,t)u$ has range $\mathbb C$, so this identity requires $J(x^*,t)=0$.
\end{proof}

Proposition~\ref{prop:simple-node} identifies a local restriction on $J$ at simple vortex nodes. For other nodal structures, however, (A5) need not require $J$ to vanish. As an example, consider the real stationary pilot wave $\psi_J(x,t)=(x_1+x_1^2)e^{-|x|^2}$, with $V=0$ and $J=-\hat H_0\psi_J$. Since both the wave and the source are real, (A5) holds with $M=0$, although $J=\hbar^2e^{-|x|^2}\ne0$ on the nodal plane $x_1=0$.

Condition (A5) holds for prescribed sources whose generated pilot waves satisfy $J=(g+\im c(t))\psi_J$ on $G$, where $g$ is real and $c(t)\ge-M$, giving $\Gamma=2c(t)/\hbar$. Another class can be constructed by localizing the source in a region where the source-free pilot wave does not vanish. The following proposition gives a sufficient smallness condition ensuring that the sourced pilot wave remains nonzero throughout this region.

\begin{proposition}[Perturbative sufficient condition for (A5)]
\label{prop:A5-perturbative}
Let $\psi_0\in H^k(\Ccfg)$, with $k>d/2+2$, and suppose that (B1) holds with constants $C,\omega$. Denote the corresponding source-free pilot wave by $\psi_{\mathrm{free}}(t):=U(t)\psi_0$. For finite $T>0$, let $J\in L^1(0,T;H^k)$ admit a continuous representative on $\Ccfg\times[0,T]$ supported in a nonempty compact set $K\subset\Ccfg\times[0,T]$ on which $\psi_{\mathrm{free}}$ does not vanish. Put $\eta_0:=\min_K|\psi_{\mathrm{free}}|>0$, and let $C_S$ be the constant of the Sobolev embedding $H^k\hookrightarrow L^\infty$. If
\begin{equation}
 \|J\|_{L^1(0,T;H^k)}\le\frac{\eta_0\hbar}{2C_SCe^{\omega T}},
 \label{eq:small-source-bound}
\end{equation}
then (A5) holds on $\Ccfg\times[0,T]$ with $M=2\max_K|J|/\eta_0$.
\end{proposition}
\begin{proof}
By Duhamel's formula, (B1) and Sobolev embedding, $\|\psi_J(t)-\psi_{\mathrm{free}}(t)\|_{L^\infty}\le C_SCe^{\omega T}\|J\|_{L^1(0,T;H^k)}/\hbar\le\eta_0/2$ for $t\in[0,T]$. Consequently, $|\psi_J|\ge\eta_0/2$ on $K$, so $\operatorname{Im}(J/\psi_J)\ge-|J|/|\psi_J|\ge-M$ there. Outside $K$, the source vanishes, so (A5) holds there, including at the nodes of the pilot wave.
\end{proof}

The nonvanishing requirement in Proposition~\ref{prop:A5-perturbative} is confined to the source support. For example, the free evolution of a Gaussian remains nonzero at every finite time; a smooth compactly supported source of sufficiently small amplitude therefore satisfies the proposition.

\begin{corollary}[Global existence for small localized sources]
\label{cor:global-small}
Let $\mathcal Z=\emptyset$ and let $V\in W^{k,\infty}(\mathbb R^d)$ be real with $k>d/2+2$. Let $\psi_0\in H^k$ and the initial ensemble satisfy (A4), and suppose $J\in C(\mathbb R;H^k)$ vanishes outside a nonempty compact set $K\subset\Ccfg\times[0,T_0]$, $T_0>0$, on which $\psi_{\mathrm{free}}$ does not vanish. If \eqref{eq:small-source-bound} holds with $T=T_0$ and the constants in Proposition~\ref{prop:A5-perturbative}, then the skew-product process is global from the initial state. For every $t\ge0$, the transported ensemble $\cP_t$ is a probability measure with density $0\le P_t\le C_0e^{2M\min(t,T_0)/\hbar}\rho(\cdot,t)$ almost everywhere, where $M=2\max_K|J|/\eta_0$.
\end{corollary}
\begin{proof}
Hypothesis (B1) follows from the regularity of $V$ as shown in Section~\ref{sec:process}. Proposition~\ref{prop:A5-perturbative} establishes (A5) on $[0,T_0]$, while the source vanishes outside this interval. Corollary~\ref{cor:global-cases}(a) therefore gives global existence. Since $\Gamma=0$ after $T_0$, its integral along any surviving trajectory satisfies $-\int_0^t\Gamma(q(s),s)\,\D s\le2M\min(t,T_0)/\hbar$. The density bound follows from Proposition~\ref{prop:jacobian}.
\end{proof}

This result establishes global probability-preserving transport for a class of weak, spatially localized and time-limited sources. After the source is switched off, $f=P/\rho$ is conserved along trajectories, so its upper bound remains uniform in time.

The role of (A5) in the global existence proof is to provide the finite-time domination of the transported ensemble by the Born intensity. In view of the Lagrangian identity \eqref{eq:density-identity}, the pointwise bound can be replaced by the following trajectory-wise condition: for every finite $T>0$, there exists a finite constant $\Lambda_T$ such that
\begin{equation}
 \sup_{\substack{q_0\in G_0,\;0\le t\le T\\t<T^+(q_0)}}\Bigl[-\int_0^t\Gamma(\chi_s(q_0),s)\,\D s\Bigr]\le\Lambda_T.
 \label{eq:A5-trajectory}
\end{equation}
This condition gives the domination bound $f_t\le C_0e^{\Lambda_T}$ on $[0,T]$. Under (A1)--(A4), the global existence argument therefore remains valid with this replacement of (A5) and domination coefficient $C_0e^{\Lambda_T}$. The original pointwise condition implies \eqref{eq:A5-trajectory} with $\Lambda_T=2MT/\hbar$, whereas \eqref{eq:A5-trajectory} directly controls the signed accumulated source contribution along the characteristics.

\begin{remark}[Moving-node counterexample]
\label{rem:A5-moving-node}
Consider the real pilot wave $\psi_J(x,t)=(x_1-\sin t)e^{-|x|^2}$ with $V=0$, generated by the prescribed source $J=\im\hbar\,\partial_t\psi_J-\hat H_0\psi_J$ evaluated on this explicit wave and initial data $\psi_0=\psi_J(\cdot,0)$. Choose the normalized initial Born density $P_0=\rho_0/\NB(0)$. These data satisfy (A1)--(A4).

On the guidance domain, $\Gamma(x,t)=-2\cos t/(x_1-\sin t)$, so that (A5) fails, as seen at $t=0$ for $x_1\downarrow0$. Since the pilot wave is real, the guidance velocity vanishes away from the nodal plane. A trajectory starting at $x_1=a$, with $0<a<1$, remains stationary until the moving nodal plane reaches it at $T^+=\arcsin a$. The slab $0<x_1<1$ has positive initial ensemble measure, so $\delta_{\pi/2,0}(\psi_0,\cP_0)\ge\cP_0(\{0<x_1<1\})>0$.

Along such a trajectory, $-\int_0^t\Gamma(q(s),s)\,\D s=2\ln[a/(a-\sin t)]$, which diverges as $t\uparrow T^+$. The alternative condition \eqref{eq:A5-trajectory} is therefore also violated. This example exhibits finite-time breakdown on the specified guidance domain $G$, even though the zero velocity can be extended across the moving nodal plane.
\end{remark}

\subsection{Global existence and the Born section}
\label{sec:exist-conseq}

Under hypotheses (A1)--(A5), Theorem~\ref{thm:global} ensures that the transported ensemble remains a probability measure for all forward times. Moreover, (A4) gives $\NB(0)>0$, and (A5) together with Eq.~\eqref{eq:NB-evolution} yields $\NB(t)\geq\NB(0)e^{-2Mt/\hbar}>0$, so that the Born section remains defined along the base evolution. For an ensemble initially on the Born section, Eq.~\eqref{eq:f-exact} gives invariance of the section if and only if $\Gamma=\avg{\Gamma}{\tilde\rho}$ along $\cP_0$-almost every trajectory for almost every time. Sufficiency follows as in Section~\ref{sec:defect}, since both measures have unit mass. Conversely, invariance forces the exponent in Eq.~\eqref{eq:f-exact} to vanish at each rational time, outside a common $\cP_0$-null set. Continuity of this time integral and differentiation almost everywhere give the claimed equality of source rates.

\begin{figure}[htbp]
\centering
\begin{tikzpicture}[x=1cm,y=1cm,font=\small,>=Latex,
  every node/.style={inner sep=2pt}]
\colorlet{reachblue}{blue!58!teal!82!black}
\colorlet{borngold}{orange!88!brown}
\colorlet{sheetborder}{blue!18!gray}
\foreach \xx/\moment in {0/{t=0},6.1/{t>0}}{
 \begin{scope}[shift={(\xx,0)}]
  \node[font=\small] at (2.35,2.95) {$\moment$};
  \shade[top color=blue!4,bottom color=blue!13]
    (0,.56) .. controls (1.50,1.35) and (3.39,.38) .. (4.68,1.08)
    -- (4.95,2.36) .. controls (3.36,1.80) and (1.58,2.72) .. (.18,1.90) -- cycle;
  \begin{scope}
   \clip (0,.56) .. controls (1.50,1.35) and (3.39,.38) .. (4.68,1.08)
    -- (4.95,2.36) .. controls (3.36,1.80) and (1.58,2.72) .. (.18,1.90) -- cycle;
   \foreach \dy in {.0,.38,.76,1.14,1.52}{
    \draw[white,line width=.35pt,opacity=.85]
     (-.2,.55+\dy) .. controls (1.50,1.34+\dy) and (3.39,.37+\dy) .. (5.12,1.17+\dy);
   }
   \foreach \gx in {.3,.95,1.6,2.25,2.9,3.55,4.2,4.85}{
    \draw[white,line width=.35pt,opacity=.85] (\gx,.25) .. controls (\gx-.12,1.08) and (\gx+.30,1.85) .. (\gx+.28,2.80);
   }
  \end{scope}
  \draw[sheetborder,line width=.65pt]
    (0,.56) .. controls (1.50,1.35) and (3.39,.38) .. (4.68,1.08)
    -- (4.95,2.36) .. controls (3.36,1.80) and (1.58,2.72) .. (.18,1.90) -- cycle;
  \node[anchor=west,text=sheetborder!75!black,font=\small] at (.12,.51) {$\Ccfg$};

  \shade[top color=reachblue!12,bottom color=reachblue!46]
    (.55,1.39) .. controls (.53,1.81) and (1.21,2.05) .. (1.95,1.93)
    .. controls (2.51,1.87) and (2.52,1.46) .. (2.05,1.27)
    .. controls (1.43,1.01) and (.71,1.03) .. (.55,1.39) -- cycle;
  \draw[reachblue,line width=.85pt]
    (.55,1.39) .. controls (.53,1.81) and (1.21,2.05) .. (1.95,1.93)
    .. controls (2.51,1.87) and (2.52,1.46) .. (2.05,1.27)
    .. controls (1.43,1.01) and (.71,1.03) .. (.55,1.39) -- cycle;
  \foreach \px/\py in {.83/1.48,1.08/1.72,1.24/1.38,1.53/1.63,1.81/1.79,1.79/1.36,2.14/1.59}{
    \fill[reachblue!68!black] (\px,\py) circle (1.35pt);
  }
  \node[text=reachblue,anchor=north,font=\footnotesize] at (1.45,.59) {$\{u\ne0\}$};
 \end{scope}
}
\begin{scope}[shift={(6.1,0)}]
 \shade[top color=borngold!9,bottom color=borngold!55]
   (2.94,1.39) .. controls (2.75,1.73) and (3.38,1.94) .. (3.88,1.93)
   .. controls (4.50,1.94) and (4.67,1.61) .. (4.21,1.35)
   .. controls (3.78,1.09) and (3.16,1.09) .. (2.94,1.39) -- cycle;
 \draw[borngold!84!black,line width=.85pt]
   (2.94,1.39) .. controls (2.75,1.73) and (3.38,1.94) .. (3.88,1.93)
   .. controls (4.50,1.94) and (4.67,1.61) .. (4.21,1.35)
   .. controls (3.78,1.09) and (3.16,1.09) .. (2.94,1.39) -- cycle;
 \node[text=borngold!80!black,anchor=north,font=\footnotesize] at (3.77,.59) {$\{w\ne0\}$};
\end{scope}
\draw[-{Latex[length=2mm]},line width=.90pt,black!62]
 (5.05,1.69)--(5.93,1.69);
\node[above,font=\footnotesize] at (5.49,1.72) {$\Phi_{t,0}$};
\node[below,font=\footnotesize] at (2.4,.04) {$\cP_0=\sigma_0$};
\node[below,font=\footnotesize] at (8.5,.04) {$\cP_t=\cP_0\ne\sigma_t$};
\fill[reachblue!35] (.06,-.88) rectangle (.36,-.67);
\draw[reachblue,line width=.65pt] (.06,-.88) rectangle (.36,-.67);
\node[anchor=west,font=\footnotesize] at (.44,-.775) {Reached Born region};
\fill[reachblue!68!black] (4.03,-.775) circle (1.65pt);
\node[anchor=west,font=\footnotesize] at (4.17,-.775) {Particle ensemble};
\fill[borngold!41] (7.56,-.88) rectangle (7.86,-.67);
\draw[borngold!84!black,line width=.65pt] (7.56,-.88) rectangle (7.86,-.67);
\node[anchor=west,font=\footnotesize] at (7.94,-.775) {New Born region};
\end{tikzpicture}
\caption{Global survival without invariance of the Born section, illustrated by Eq.~\eqref{eq:disjoint-support-source}. The blue region is the nonvanishing region of $u$, occupied by the stationary particle ensemble (dots) at both times. The source activates the disjoint region of $w$ (amber), which carries Born intensity for $t>0$ but no particle-ensemble mass. Curved sheets represent schematic views of configuration space; the shaded regions indicate where the respective intensities are nonzero, not their magnitudes.}
\label{fig:born-reachable}
\end{figure}
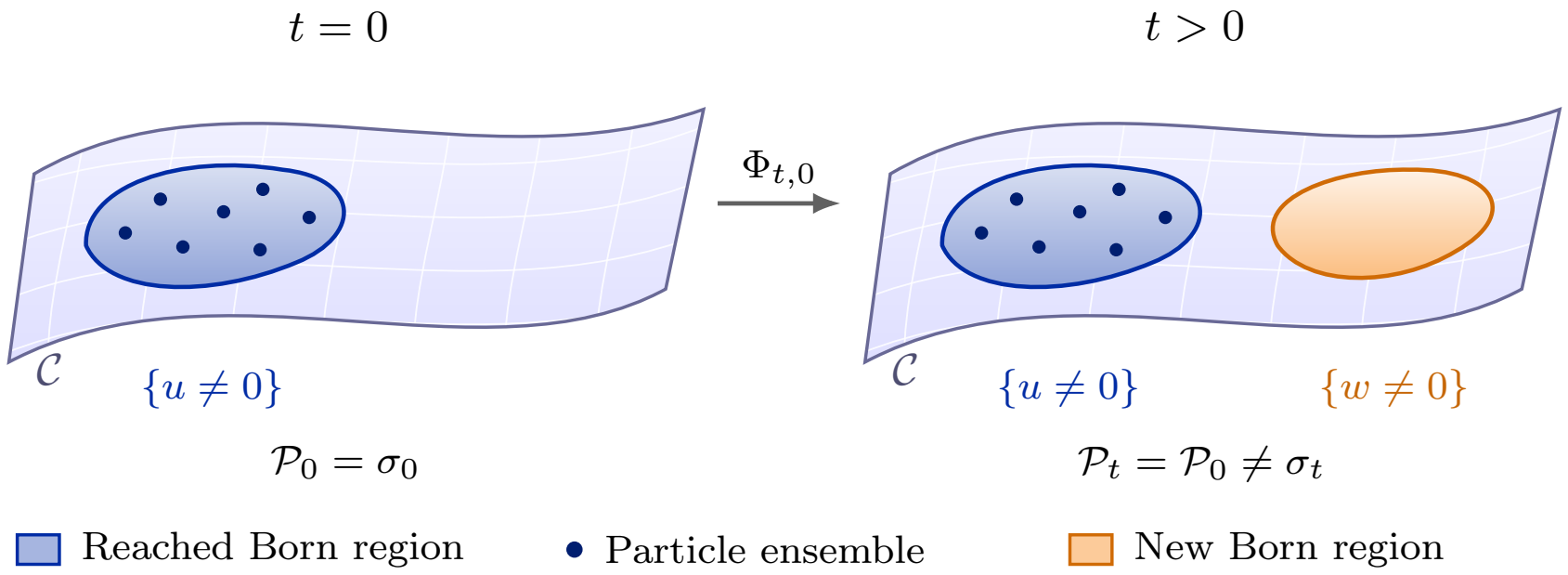

Global existence alone, however, does not imply that the reachable region carries the full Born measure at subsequent times. To see this, consider two nonzero real functions $u,w\in C_c^\infty(\mathbb R^d)$ with disjoint supports and a smooth function $b(t)$ that vanishes for $t\leq0$ and is positive and increasing for $t>0$. With the free Hamiltonian, prescribe the pilot wave and source by
\begin{equation}
 \psi_J=u+b(t)w,\qquad J=\im\hbar b'(t)w-\hat H_0\psi_J.
 \label{eq:disjoint-support-source}
\end{equation}
With $P_0=u^2/\|u\|_{L^2}^2$, the initial ensemble is on the Born section. Since $v=0$ wherever $\psi_J\ne0$, it remains stationary on $\{u\ne0\}$, with $\cP_t=\cP_0$ for all $t\ge0$. These data satisfy (A1)--(A5), with $M=0$ since $\operatorname{Im}(\bar\psi_J J)=\hbar bb'w^2\geq0$. Nevertheless, the Born weight $\NB(t)=\|u\|_{L^2}^2+b(t)^2\|w\|_{L^2}^2$ increases, while $\sigma_t(\{w\ne0\})=b(t)^2\|w\|_{L^2}^2/\NB(t)>0$ for $t>0$, although $\cP_t(\{w\ne0\})=0$ (Fig.~\ref{fig:born-reachable}). The source thus generates structural nonequilibrium from an initially Born-distributed ensemble without any particle motion, illustrating the independence of global existence from Born-section invariance.

\FloatBarrier

\section{Conclusion}
\label{sec:conclusion}

The mathematical structure of source-extended de Broglie--Bohm theory is naturally described by a fiber bundle over the space of pilot waves. The absence of back-reaction from the particle ensemble on the wave determines a skew-product evolution in which the base evolves independently, while the guidance field transports the ensemble between fibers. The sequential Hamiltonian formulation provides the Hamiltonian counterpart of this geometrical structure. Quantum equivariance is expressed geometrically as invariance of the Born section, a property that need not survive the introduction of a source.

Under appropriate Hamiltonian and wave regularity hypotheses (A1)--(A3), the principal analytical result is forward global existence of the trajectories for $\cP_0$-almost every initial configuration, given initial Born domination (A4) and the one-sided source bound (A5). The exact Lagrangian identity~\eqref{eq:density-identity} supplies the domination estimate replacing partial equivariance in the first-moment approach to global existence \cite{berndl1995global_existence,teufel2005simple}. The resulting dynamics, including Coulomb-type potentials, preserves ensemble probability even when the Born weight $\NB$ changes. Crucially, the example of Section~\ref{sec:exist-conseq} shows that the source can generate structural nonequilibrium from a Born-distributed ensemble while preserving global existence.

The source bound (A5) identifies a sufficient regime of global dynamics and reveals a particular sensitivity to the nodal structure of the pilot wave. The moving-node example demonstrates the possibility of finite-time termination outside this regime. Further analytical questions concern more general singular sets, stability of the fiber evolution under perturbations of the guidance field, and controllability of the ensemble through the source. The subquantum fiber bundle provides a common mathematical framework for these problems.

\appendix
\renewcommand{\thetheorem}{\Alph{section}.\arabic{theorem}}

\section{Regularity of the Wave Function}
\label{app:regularity}
The global existence theorem requires the regularity assumption (A3) on the sourced pilot wave. We establish sufficient conditions for this regularity for both regular and singular potentials, using the mass-scaled coordinates of Section~\ref{sec:exist-setting}. For singular potentials, we adapt the smooth-vector regularity argument of \cite[Appendix]{berndl1995global_existence} to the sourced evolution.

\begin{lemma}[Regularity and identification]
\label{lem:regularity}
\begin{enumerate}
\item[(a)] Let $\mathcal Z=\emptyset$ and $V\in W^{k,\infty}(\mathbb{R}^d)$ be real with $k>d/2+2$, suppose (B1), and let $\psi_0\in H^k$ and $J\in C(\mathbb{R};H^k)$. Then (A3) holds.
\item[(b)] Let (A1) hold with $V\in C^\infty(\Ccfg_{\mathcal Z})$, let $\psi_0\in C^\infty(\hat H)=\bigcap_{n\ge1}D(\hat H^n)$ and $J\in C(\mathbb{R};C^\infty(\hat H))$, where $C^\infty(\hat H)$ carries the Fr\'echet topology of the graph norms of $\hat H^n$. Then (A3) holds.
\item[(c)] Under (A1)--(A3), the classical wave represents the Duhamel solution at each time and its gradient agrees almost everywhere with the weak gradient. For almost every $t$, its classical temporal derivative agrees almost everywhere in $x$ with the $L^2$ derivative $-\frac\im\hbar(\hat H\psi_J+J)$, with $\int_0^T\|\partial_t\psi_J\|\,\D t<\infty$ for every finite $T>0$.
\end{enumerate}
\end{lemma}
\begin{proof}
(a) By Theorem~\ref{thm:base}, $\psi_J\in C(\mathbb{R};H^k)$, and $H^k\hookrightarrow C_{\mathrm b}^2$ by~\eqref{eq:sobolev-embedding}, so $\psi_J$, its first two spatial derivatives and $J$ are jointly continuous. Since $V\in W^{k,\infty}$, we have $\hat H\psi_J\in C(\mathbb{R};H^{k-2})$. The $L^2$ evolution equation of Theorem~\ref{thm:base} therefore has a continuous $H^{k-2}$-valued right-hand side. Integrating it in $H^{k-2}$ gives $\psi_J\in C^1(\mathbb R;H^{k-2})$. The embedding $H^{k-2}\hookrightarrow C_{\mathrm b}$ then establishes joint continuity of $\partial_t\psi_J$ and the pointwise equation.

(b) The propagator $U(t)$ is strongly continuous and unitary on each $D(\hat H^n)$ with the graph norm. Applying the Duhamel formula~\eqref{eq:duhamel} in every such graph norm gives $\psi_J\in C(\mathbb R;C^\infty(\hat H))$. Since $\hat H$ acts continuously on $C^\infty(\hat H)$, the evolution equation has a continuous right-hand side in each graph norm; integration there yields $\psi_J\in C^1(\mathbb R;C^\infty(\hat H))$.

For $u\in D(\hat H)\subset H^1$, testing the form identity against $\varphi\in C_c^\infty(\Ccfg_{\mathcal Z})$ gives $\langle\varphi,\hat Hu\rangle=\frac{\hbar^2}{2}\int\nabla\bar\varphi\cdot\nabla u\,\dOm+\int V\bar\varphi u\,\dOm$, hence $\hat Hu=-\frac{\hbar^2}{2}\Delta u+Vu$ in distributions on $\Ccfg_{\mathcal Z}$. Since $V$ is smooth there, interior elliptic regularity \cite[Sec.~6.3.1, Thm.~2]{evans1998pde} gives $\|u\|_{H^{m+2}(O)}\le C(\|\hat Hu\|_{H^m(O')}+\|u\|_{L^2(O')})$ for open $O\Subset O'\Subset\Ccfg_{\mathcal Z}$ whenever $\hat Hu\in H^m(O')$, $m\ge0$ an integer. Applying this estimate inductively to $\hat Hu\in D(\hat H^{n-1})$ on nested open sets yields, for $n\ge1$ and $u\in D(\hat H^n)$,
\begin{equation}
 \|u\|_{H^{2n}(O)}\le C_{O,n}\sum_{j=0}^{n}\|\hat H^j u\|_{L^2},
 \qquad O\Subset\Ccfg_{\mathcal Z},
 \label{eq:local-elliptic-regularity}
\end{equation}
Thus $\psi_J\in C^1(\mathbb R;H^{2n}(O))$ and $J\in C(\mathbb R;H^{2n}(O))$ for every $n$. Local Sobolev embedding for $2n>d/2+2$, applied on balls compactly contained in $\Ccfg_{\mathcal Z}$, supplies the joint continuity required by (A3); the distributional equation consequently holds pointwise.

(c) By (A3) the classical wave represents the Duhamel solution at every time (continuity of both in distributions extends any almost-everywhere-in-time identification to all times). Since $\psi_J(t)\in D(\hat H)\subset H^1$ by Lemma~\ref{lem:apriori} and (A1), testing on $\Ccfg_{\mathcal Z}$ identifies the classical and weak gradients almost everywhere, and $\mathcal Z$ is Lebesgue-null. The distributional identity $\hat H\psi_J=-\frac{\hbar^2}2\Delta\psi_J+V\psi_J$ on $\Ccfg_{\mathcal Z}$ follows from the form identity used in part (b), which does not require smoothness of $V$. For almost every $t$, $J(t)\in D(\hat H)$ and the classical equation gives $\partial_t\psi_J=-\frac\im\hbar(\hat H\psi_J+J)$ almost everywhere in $x$, the time-integrable $L^2$ derivative from Lemma~\ref{lem:apriori}.
\end{proof}

\bibliographystyle{unsrt}
\section*{References}

\end{document}